\documentclass[a4paper,twocolumn,11pt,noarxiv]{quantumarticle}
\pdfoutput=1
\usepackage[utf8]{inputenc}
\usepackage[english]{babel}
\usepackage[T1]{fontenc}
\usepackage{amsmath}
\usepackage{hyperref}

\usepackage{lipsum}
\usepackage{bm}
\usepackage{physics}
\usepackage{bbm}

\newcommand{\dm}{\rho}
\newcommand{\I}{\mathrm{i}}

\begin{document}

\title{Template demonstrating the quantumarticle document class}

\title{Analytical and adaptive variational dynamics of open quantum systems in phase space}

\author{Leo Goutte} 
\orcid{0000-0002-7084-1572}
\email{leo.goutte@epfl.ch}
\author{Vincenzo Savona}
\orcid{0000-0002-8984-6584}
\email{vincenzo.savona@epfl.ch}
\affiliation{Institute of Physics, Ecole Polytechnique Fédérale de Lausanne (EPFL), CH-1015 Lausanne, Switzerland}
\affiliation{Center for Quantum Science and Engineering, Ecole Polytechnique Fédérale de Lausanne (EPFL), CH-1015 Lausanne, Switzerland}

\begin{abstract}
  We derive fully analytical equations of motion for the variational multi-Gaussian dynamics of open bosonic systems in phase space, building on the work of Tosca \textit{et al.}\ [Phys.\ Rev.\ X \textbf{16}, 031077 (2026)]. Exploiting the Gaussian structure of the ansatz, the quantum geometric tensor and the Liouvillian gradient reduce to closed-form Gaussian pair overlaps and multidimensional Hermite polynomials, removing the need for automatic differentiation. Compared to automatic differentiation, the computational cost of the analytical gradients is up to two orders of magnitude cheaper, and they allow a significantly more expressive ansatz at comparable cost. We use them to simulate the stabilization, bit-flip rates, and a CNOT gate of two-mode cat qubits far from the adiabatic regime, where non-Gaussian correlations between memory and buffer require a multi-Gaussian representation of the state including up to $256$ Gaussians. Finally, we introduce an adaptive scheme in which the number of Gaussians is dynamically varied to keep the variational residual constant, further improving the efficiency of the variational dynamics.
\end{abstract}

Systems of interacting bosons are ubiquitous in physics, from photons in optical and microwave cavities to collective excitations in atomic and solid-state platforms~\cite{carusotto_quantum_2013, blais_circuit_2021, sieberer_universality_2025}. Their dynamics is shaped by the interplay of driving, dissipation, and nonlinearity, and must be treated as an open quantum system~\cite{breuer_theory_2002}. The simulation of these systems is challenging due to the large required Fock-space cutoffs, a difficulty compounded by the number of modes and the fact that the state being simulated is a density matrix rather than a wavefunction. These difficulties are particularly pressing in quantum computing, where bosonic modes are a leading platform for hardware-efficient error correction~\cite{gottesman_encoding_2001, mirrahimi_dynamically_2014}. Here, the modes are often strongly driven and thus, require large Fock-space cutoffs in order to accurately simulate the system. 



Phase-space methods offer a route around this bottleneck.
Contrary to the usual Hilbert-space methods which represent operators as matrices in a Fock space, operators in phase space are differential operators acting on multivariate functions~\cite{polkovnikov_phase_2010}. The state of an open quantum system is now given by the Wigner function, a quasiprobability distribution over real quadratures which evolves according to the phase-space analog of the Lindblad master equation. This partial differential equation is not generally solvable in closed form, and one must therefore resort to approximate methods. Among the most promising of these is to parametrize the Wigner function and evolve its parameters with the time-dependent variational principle (TDVP)~\cite{eeltink_variational_2023}, in analogy with tensor-network~\cite{haegeman_time-dependent_2011, haegeman_unifying_2016, orus_tensor_2019} and neural-network~\cite{nagy_variational_2019,vicentini_variational_2019,hartmann_neural-network_2019,yoshioka_constructing_2019} ansatze in Hilbert space. If the ansatz is expressive enough, the variational phase-space dynamics will reproduce the true dynamics to a good accuracy. The question now becomes one of choosing an ansatz that is both expressive enough to be useful and cheap enough to be practical. 


Sums of Gaussian functions are a natural candidate. With complex centres, a linear combination of Gaussians can represent non-Gaussian states with negative Wigner functions; a Schr\"odinger cat state, for instance, is exactly a sum of four Gaussian terms~\cite{bourassa_fast_2021, walschaers_non-gaussian_2021}. Linear combinations of Gaussian or coherent states have been used to simulate bosonic qubits including GKP states~\cite{bourassa_fast_2021}, Gaussian circuits with non-Gaussian inputs~\cite{dias_classical_2024,hahn_classical_2025}, general quantum-optical circuits~\cite{marshall_simulation_2023,solodovnikova_fast_2025}, and the dissipative dynamics of quantum impurity models~\cite{qu_variational_2025}. In all cases, the number of Gaussian terms sets both the accuracy and the cost of the simulation~\cite{dias_classical_2024,hahn_classical_2025}. Recently, a variational multi-Gaussian (VMG) ansatz for the Wigner function was shown to capture the dynamics of two-dimensional driven-dissipative Bose--Hubbard lattices of up to $144$ modes deep in the quantum regime~\cite{tosca_variational_2026}. The same strategy has since been extended to spin systems~\cite{tosca_variational_2026-1} and applied to quantum trajectories~\cite{li_variational_2026}.


In Ref.~\cite{tosca_variational_2026}, the TDVP equations of motion are evaluated by combining the analytical structure of Gaussian functions with automatic differentiation (AD)~\cite{baydin_automatic_2018}. The phase-space integrals entering the quantum geometric tensor and the Liouvillian gradient are expressed as derivatives of a Gaussian generating function with respect to auxiliary sources, while derivatives with respect to the variational parameters are taken in a further AD pass. For quartic Hamiltonians and quadratic collapse operators, the Liouvillian terms require derivatives of the generating function up to fourth order.
Since the memory cost of nested AD grows rapidly with the derivative order, Ref.~\cite{tosca_variational_2026} resorts to Taylor-mode AD for the source derivatives. However, the same Gaussian structure that yields the generating function in closed form also determines all of its derivatives~\cite{mitroy_theory_2013, fedorov_analytic_2016, richings_quantum_2015, hasegawa_variational_2015}. It is therefore natural to expect that a multi-Gaussian ansatz admits fully analytical gradients, making AD superfluous for this particular representation of the Wigner function.


In this work, we derive these analytical gradients and the resulting equations of motion. Two properties make this derivation possible: the product of two Gaussians is again a Gaussian, so that every phase-space integral reduces to a closed-form pair overlap, and a derivative with respect to a covariance entry equals a second derivative with respect to the centre. Every entry of the quantum geometric tensor and of the Liouvillian gradient then follows from multidimensional Hermite polynomials. In the cases considered in this work, these Hermite polynomials are at most fourth order. Combined with the TDVP, this yields closed-form equations of motion for any polynomial Hamiltonian and collapse operators, including time-dependent ones. The analytical gradients agree with AD to $\sim 10^{-14}$ and are two orders of magnitude cheaper for $M = 4$ modes. We use them to simulate the stabilization, the bit-flip rate, and a CNOT gate of two-mode cat qubits far from the adiabatic regime, where up to $N_G = 256$ Gaussians are required. Finally, we develop an adaptive scheme, where $N_G$ is varied adaptively along the dynamics, using the variational residual as a control parameter.


The paper is organized as follows. In Sec.~\ref{sec:oqs}, we review the phase-space formulation of the master equation, the TDVP, and the VMG ansatz. In Sec.~\ref{sec:analytic_gradients}, we present the analytical gradients, the resulting equations of motion, and their cost. In Sec.~\ref{sec:numerics}, we validate them against AD on a lattice of coupled parametric Kerr oscillators. In Sec.~\ref{sec:cats}, we apply the method to single- and two-mode cat qubits and to a CNOT gate. In Sec.~\ref{sec:adaptive}, we introduce an adaptive scheme for $N_G$, and we conclude in Sec.~\ref{sec:conclusion}.

\section{Open quantum systems in phase space}\label{sec:oqs}

The state of a quantum system is given by the density matrix $\dm$, which evolves in time under the Markovian assumption according to the Lindblad master equation ($\hbar = 1$)~\cite{breuer_theory_2002}
\begin{equation}\label{eq:lindblad}
    \dot \dm = -\I [H, \dm] + \sum_k\mathcal{D}[L_k]\dm = \mathcal{L}\dm.
\end{equation}
The unitary dynamics is described by $H$, the Hamiltonian of the system. The dissipative dynamics, due to the interaction of the system with its environment, is captured by the collapse operators $L_k$ through the dissipation superoperator $\mathcal{D}[L_k]\dm = L_k \dm L_k^\dagger - \{L_k^\dagger L_k, \dm\}/2$. The generator of the evolution is the Liouvillian superoperator $\mathcal{L}$, and the formal solution is given by $\dm(t) = \exp(\mathcal{L}t)\dm_0$ for some initial state $\dm_0$. For multimode bosonic systems, the state $\dm$ acts on a Fock space and the Hamiltonian and collapse operators can be built from the collection of ladder operators $\{a_j\}_{j = 1}^M$ which satisfy the usual commutation relations $[a_i, a_j^\dagger] = \delta_{ij}$ and $[a_i, a_j] = 0$.

\subsection{Phase-space representation}

The \textit{Hilbert-space} representation of quantum mechanics with $\dm$ is not the only way to treat an open quantum system. Another representation, which by construction yields identical observables, is given by the \textit{phase-space} representation~\cite{polkovnikov_phase_2010}. Here, the object of interest is the Wigner function $W(\bm q, \bm p)$, a normalized quasiprobability distribution in phase space\footnote{Here, \textit{quasiprobability} refers to the notion that the Wigner function may be negative, though it is normalized and so are all its marginals.}. It is defined in terms of the density matrix as
\begin{equation}\label{eq:wigner}
    W(\bm q, \bm p) = \frac{1}{(2\pi)^M} \int d \bm y \bra{\bm q - \frac{\bm y}{2}} \dm \ket{\bm q + \frac{\bm y}{2}} e^{i \bm p \cdot \bm y}.
\end{equation}
The variables $\bm{q} = (q_1, \dots, q_M)$ and $\bm{p} = (p_1, \dots, p_M)$ are the phase-space real quadratures. In the following, we define $\bm \xi = (\bm q, \bm p)$ for notational economy.

In phase space, the operators acting on the density matrix are replaced by differential operators acting on the Wigner function. In particular, the dynamics of $W(\bm q, \bm p)$ is generated by $\mathcal{L}_W$ analogously to its Hilbert-space counterpart $\mathcal{L}$. It is given by the master equation
\begin{equation}\label{eq:wigner_eom}
    \dot W = \{ H_{W}, W \}_{\rm MB} + \sum_{k} \mathcal{D}_W[L_k] W = \mathcal{L}_W W,
\end{equation}
where $\{\cdot , \cdot\}_{\rm MB}$ is the Moyal bracket and $\mathcal{D}_W[L_k]W$ is the dissipator's Weyl symbol, defined in further detail in Appendix~\ref{app:phase_space}.

\subsection{Phase-space TDVP}\label{sec:tdvp}

Solving the differential equation~\eqref{eq:wigner_eom} is not generally possible, and various approximations must be applied in order to proceed. One standard approach is the truncated Wigner approximation (TWA), which, as the name implies, consists of truncating Eq.~\eqref{eq:wigner_eom} to its leading-order terms in $\hbar$~\cite{polkovnikov_phase_2010}. In particular, the Moyal bracket then reduces to the Poisson bracket, and the dynamics is described by the Fokker-Planck equation, which is generally unable to adequately capture the evolution of the Wigner function's negativity. 

A different approach altogether consists in parameterizing the state and applying the variational principle in order to evolve the parameters~\cite{yuan_theory_2019}. This approach has proven tremendously successful in Hilbert space (see, e.g., applications to Tensor Network~\cite{haegeman_time-dependent_2011, haegeman_unifying_2016, orus_tensor_2019} and Neural Quantum State ansatze~\cite{nagy_variational_2019, vicentini_variational_2019, hartmann_neural-network_2019, yoshioka_constructing_2019}). In phase space, one may apply the same variational methods and parametrize the Wigner function in terms of some parameters $\bm\theta$, $W_{\bm{\theta}} (\bm \xi)$.
The phase-space dynamics is then given by the Dirac--Frenkel Variational Principle (TDVP),
\begin{equation}\label{eq:tdvp}
    T \cdot \frac{d \bm \theta}{dt} = \bm V,
\end{equation}
where $T$ is the quantum geometric tensor and $\bm V$ the Liouvillian gradient, both defined as integrals in phase space:
\begin{align}
    T =& \int d\lambda \left(\nabla_{\bm \theta} W_{\bm{\theta}} (\bm \xi)\right) \otimes \left(\nabla_{\bm \theta} W_{\bm{\theta}} (\bm \xi)\right), \label{eq:T} \\
    \bm V =& \int d\lambda \left( \nabla_{\bm \theta} W_{\bm{\theta}} (\bm \xi) \right) \mathcal{L}_W W_{\bm{\theta}} (\bm \xi), \label{eq:V}
\end{align}
where we have defined $d\lambda = (2\pi)^M d^{2M}\bm \xi$. The parameters may then be updated by integrating the differential equation set by $d\bm\theta / dt = T^{-1} \cdot \bm V$. In what follows, we refer to both $T$ and $\bm V$ as \textit{the gradient}. Further details on the computational implementation of the gradient are discussed in Appendix~\ref{app:implementation}.

In order to certify the accuracy of the variational dynamics, we define the residual $r$ as the norm of the difference between the full and projected dynamics\footnote{The norm is defined via the inner product in phase space, $|| f(\bm\xi) ||^2 = \expval{f(\bm\xi), f(\bm\xi)} = \int d\lambda f(\bm\xi)^2$.},
\begin{equation}\label{eq:variational_residual}
    r^2 = || \mathcal{L}_W W - \dot W ||^2 = || \mathcal{L}_W W||^2 - 2 \bm V \cdot \dot{\bm\theta} + \dot{\bm\theta} \cdot T \cdot \dot{\bm\theta} .
\end{equation}
Since it may easily be computed without the exact state, $r$ is a natural measure of the ansatz's expressivity and is expected to decrease with increasing $N_G$. It is later employed as the control parameter of an adaptive variational dynamics (see Sec.~\ref{sec:adaptive}).

\subsection{Multi-Gaussian ansatz}

In a seminal work, Ref.~\cite{tosca_variational_2026} employed a VMG ansatz to efficiently simulate bosonic open quantum systems in phase space. 
Following their notation, the VMG represents the Wigner function as a sum of complex-centred Gaussians~\cite{bourassa_fast_2021, walschaers_non-gaussian_2021, eeltink_variational_2023},
\begin{equation}\label{eq:vmg_ansatz}
    W(\bm \xi;\bm \theta) = \sum_{j = 1}^{N_G} \mathrm{Re} [G(\bm \xi; \bm \theta_j)].
\end{equation}
Each Gaussian is defined as
\begin{equation}\label{eq:gaussian}
    \begin{aligned}
        G(\bm \xi; \bm \theta_j) =& \frac{c_j}{(2\pi)^M \sqrt{\det(\Sigma_j)}} \\
    &\times \exp\left[- \frac{1}{2} (\bm \xi - \bm \mu_j)^\top \Sigma_j^{-1} (\bm \xi - \bm \mu_j)\right] \\
    =& c_j \mathcal{N}(\bm\xi; \bm \mu_j , \Sigma_j) ,
    \end{aligned}
\end{equation}
with $\bm \theta_j = (c_j, \bm \mu_j , \Sigma_j)$ and the normalized Gaussian $\mathcal{N}(\bm\xi; \bm \mu_j , \Sigma_j)$. Note that the weights $c_j$ are complex. The vector of all parameters is $\bm \theta = (\bm \theta_1, \dots, \bm \theta_{N_G})$.

The VMG ansatz presents many advantages. For one, it is expressive enough to capture states with negative fringes, such as the Schrödinger cat qubit, due to its complex centres~\cite{bourassa_fast_2021, walschaers_non-gaussian_2021}. Moreover, its expressivity can be controlled by varying $N_G$, trading accuracy for computational cost~\cite{tosca_variational_2026}. 

Finally, the Gaussian structure of the ansatz may be utilized in order to obtain fully analytical gradients. Analytic matrix elements and energy gradients of shifted correlated Gaussians are standard in variational few-body calculations~\cite{mitroy_theory_2013, fedorov_analytic_2016}, where they serve to minimize a stationary energy. To the best of the authors' knowledge, they have not been used for time-dependent variational dynamics of open quantum systems, i.e. to write $T$ and $\bm V$ in closed form. In Ref.~\cite{tosca_variational_2026}, the authors leverage the analytical structure of Gaussian functions to compute gradients via AD. In this work, we argue that the use of AD is superfluous, since the VMG admits \textit{analytical} gradients which come at a fraction of the computational cost and agree to machine precision with AD. These gradients are presented in the following section.


\section{Analytical gradients}
\label{sec:analytic_gradients}

The Gaussian structure of the VMG ansatz, Eqs.~\eqref{eq:vmg_ansatz} and~\eqref{eq:gaussian}, allows the phase-space integrals defining the gradient, Eqs.~\eqref{eq:T} and~\eqref{eq:V}, to be carried out in closed form. Two properties make this possible. First, the product of two Gaussians is again a Gaussian, so that every phase-space integral reduces to a pair overlap obtained by completing the square. Second, a derivative with respect to a covariance entry equals a second derivative with respect to the centre, while a derivative with respect to a weight simply removes it. Every entry of $T$ and $\bm V$ therefore follows from derivatives of a single Gaussian with respect to the Gaussian centres. Below, we present only the main results. Further details of the derivation are given in Appendix~\ref{app:derivation}, and of the implementation in Appendix~\ref{app:implementation}.

\subsection{Quantum geometric tensor}

The gradient consists of two parts: $T$ and $\bm V$. We begin with the former. For simplicity, we first set all weights to $c_i = 1$ and work with the complex Gaussians $\mathcal{N}_i \equiv \mathcal{N}(\bm\xi; \bm\mu_i, \Sigma_i)$, postponing the weights and real parts of Eq.~\eqref{eq:vmg_ansatz} to the end of the derivation. Since the parameters of Gaussian $i$ enter the ansatz only through $\mathcal{N}_i$, substituting it into Eq.~\eqref{eq:T} shows that the entry of $T$ coupling a parameter $r$ of Gaussian $i$ to a parameter $s$ of Gaussian $j$ is
\begin{equation}
    T_{rs} = \int d\lambda\, \partial_r \mathcal{N}_i\, \partial_s \mathcal{N}_j = \partial_r \partial_s \int d\lambda\, \mathcal{N}_i \mathcal{N}_j,
    \label{eq:T_pair}
\end{equation}
where the parameters $r, s$ are the components of either centres $(\bm \mu_i)_k$ or covariances $(\Sigma_i)_{kl}$. In the second step, we have taken the derivatives outside the integral, carefully varying the two Gaussians independently even when $i = j$. Each entry of $T$ is thus a second derivative of the integral of a pair of Gaussians.

This integral is readily evaluated by completing the square, yielding the overlap between two Gaussians as
\begin{equation}
    \mathcal{K}_{ij} = \int d\lambda \, \mathcal{N}_i \mathcal{N}_j = \frac{\exp\!\left(-\frac{1}{2}\bm\delta^\top P \bm\delta\right)}{\sqrt{\det(\Sigma_i + \Sigma_j)}},
    \label{eq:pair_overlap}
\end{equation}
where $\bm\delta = \bm\mu_i - \bm\mu_j$, $P = (\Sigma_i + \Sigma_j)^{-1}$, $\bm u = P\bm\delta$. The derivatives of $\mathcal{K}_{ij}$ with respect to centres and covariances can be recast as derivatives with respect to $\bm \delta$ only. Indeed, since $\mathcal{K}_{ij}$ depends on the centres only through their difference, the centre derivatives are $\partial_{\bm\mu_i} = \partial_{\bm\delta}$ and $\partial_{\bm\mu_j} = -\partial_{\bm\delta}$. Now for the covariances, a derivative with respect to an upper-triangular covariance entry ($k \le l$) reduces to two centre derivatives by Price's theorem~\cite{vladimirov_quantum_2014},
\begin{equation}
    \partial_{(\Sigma_i)_{kl}} \mathcal{N}_i = \zeta_{kl}\, \partial_{(\bm\mu_i)_k} \partial_{(\bm\mu_i)_l} \mathcal{N}_i,
    \label{eq:heat_identity}
\end{equation}
where $\zeta_{kk} = \tfrac{1}{2}$ and $\zeta_{k<l} = 1$. Every entry of $T$ is therefore a derivative of $\mathcal{K}_{ij}$ with respect to $\bm\delta$, of order two to four, the fourth order arising from two covariance derivatives.

We are now tasked to find the $\bm \delta$-derivatives of $\mathcal{K}_{ij}$ up to fourth order. Since $\mathcal{K}_{ij}$ is a Gaussian in $\bm\delta$, each of these derivatives is $\mathcal{K}_{ij}$ times a Hermite polynomial in $\bm u$,
\begin{equation}
    \begin{aligned}
        \partial_{\delta_k}\mathcal{K}_{ij} &= \mathcal{K}_{ij}\, \mathcal{H}_k, \\
        \partial_{\delta_k}\partial_{\delta_l}\mathcal{K}_{ij} &= \mathcal{K}_{ij}\, \mathcal{H}_{kl}, \\
        \partial_{\delta_k}\partial_{\delta_l}\partial_{\delta_m}\mathcal{K}_{ij} &= \mathcal{K}_{ij}\, \mathcal{H}_{klm}, \\
        \partial_{\delta_k}\partial_{\delta_l}\partial_{\delta_m}\partial_{\delta_n}\mathcal{K}_{ij} &= \mathcal{K}_{ij}\, \mathcal{H}_{klmn},
    \end{aligned}
    \label{eq:delta_derivs}
\end{equation}
where $k, l, m, n$ each run over $1, \dots, 2M$ and may coincide; e.g., $\mathcal{H}_{kk}$ corresponds to $\partial_{\delta_k}^2$. The relation Eq.~\eqref{eq:delta_derivs} in fact defines the Hermite polynomials $\mathcal{H}$~\cite{riley_methods_2006}. Their degree equals their number of indices, e.g., $\mathcal{H}_k = -u_k$ and $\mathcal{H}_{kl} = u_k u_l - P_{kl}$. Their explicit form stems from a simple recurrence, presented in Appendix~\ref{app:derivation}.

Now restoring the weights as parameters, it is readily seen from Eq.~\eqref{eq:gaussian} that a derivative with respect to $c_i$ simply removes $c_i$. Ordering the derivatives with respect to Gaussian $i$ as $(c_i, (\bm\mu_i)_k, (\Sigma_i)_{kl})$ and those with respect to Gaussian $j$ as $(c_j, (\bm\mu_j)_m, (\Sigma_j)_{mn})$, with $k \le l$ and $m \le n$, the second derivatives of $c_i c_j \mathcal{K}_{ij}$, the integrand in the definition of $T$, form the schematic pair block
\begin{widetext}
    \begin{equation}
    T^{(ij)} = \mathcal{K}_{ij}
    \setlength{\arraycolsep}{2pt}
    \begin{pmatrix}
        1 & -c_j \mathcal{H}_m & c_j \zeta_{mn} \mathcal{H}_{mn} \\
        c_i \mathcal{H}_k & -c_i c_j \mathcal{H}_{km} & c_i c_j \zeta_{mn} \mathcal{H}_{kmn} \\
        c_i \zeta_{kl} \mathcal{H}_{kl} & -c_i c_j \zeta_{kl} \mathcal{H}_{klm} & c_i c_j \zeta_{kl} \zeta_{mn} \mathcal{H}_{klmn}
    \end{pmatrix}\!,
    \label{eq:T_block}
\end{equation}
\end{widetext}
where the minus signs stem from $\partial_{\bm\mu_j} = -\partial_{\bm\delta}$. Finally, restoring the real part by using the fact that $\mathrm{Re}(G_j) = \frac{1}{2}(G_j + \bar G_j)$, each block of $T$ is half the real part of the sum of Eq.~\eqref{eq:T_block} for the pairs $(G_i, G_j)$ and $(G_i, \bar G_j)$, expressed in the real coordinates $\bm\phi$ of the weights, centres and covariances. The chain rule with the Jacobian $J = \partial\bm\phi/\partial\bm\theta$ then gives $T = J^\top T_{\bm\phi} J$ in the variational parameters (Appendix~\ref{app:derivation}). The pair blocks are thus always computed in the same coordinates, and a change of parametrization only changes $J$.

\subsection{Liouvillian gradient}

The Liouvillian gradient $\bm V$ may be obtained following the same logic as for $T$. With $c_i = 1$, substituting the ansatz into Eq.~\eqref{eq:V} gives, for a parameter $r$ of Gaussian $i$,
\begin{equation}
    V_r = \sum_{j=1}^{N_G} \partial_r \int d\lambda\, \mathcal{N}_i\, \mathcal{L}_W \mathcal{N}_j,
\end{equation}
again a derivative of an integral over a pair of Gaussians, now with $\mathcal{L}_W$ acting on $\mathcal{N}_j$. Since $H$ and the $L_k$ are polynomials in the ladder operators, moving all derivatives to the right of all coordinates casts $\mathcal{L}_W$ into a finite sum of monomials~\cite{gardiner_quantum_2004, weimer_simulation_2021},
\begin{equation}
    \mathcal{L}_W = \sum_\nu \ell_\nu \, \xi_{k_1}\cdots\xi_{k_a} \partial_{\xi_{m_1}}\cdots\partial_{\xi_{m_b}},
\end{equation}
with real coefficients $\ell_\nu$. Integrated against the pair, each monomial again yields $\mathcal{K}_{ij}$ times a Hermite polynomial, in which each coordinate $\xi_k$ is replaced by a component $m_k$ of the product centre and each derivative $\partial_{\xi_m}$ by $-u_m$ (Appendix~\ref{app:derivation}). Summing over monomials,
\begin{equation}
    \int d\lambda\, \mathcal{N}_i\, \mathcal{L}_W \mathcal{N}_j = \mathcal{K}_{ij} \Lambda_{ij},
    \label{eq:Lambda_poly}
\end{equation}
with $\Lambda_{ij} = \sum_\nu \ell_\nu \mathcal{H}(\omega_\nu; \bm b, Q)$ and where $\bm b = (\bm m, -\bm u)^\top$ collects these replacements, $Q$ is a $4M \times 4M$ matrix built from $\Sigma_i$, $\Sigma_j$ and $P$, and the index list $\omega_\nu$ records which components of $\bm b$ the factors of the $\nu$-th monomial address. For instance, $q_1\partial_{p_1}$ addresses $m_1$ and $-u_{M+1}$.

The derivatives with respect to the parameters of Gaussian $i$ then follow as for $T$. Varying only $\mathcal{N}_i$, including when $i = j$, and writing $\partial_k \equiv \partial_{(\bm\mu_i)_k}$, the pair contribution to the entries of Gaussian $i$, ordered as $(c_i, (\bm\mu_i)_k, (\Sigma_i)_{kl})$, reads
\begin{equation}
    \bm V^{(ij)} =
    \begin{pmatrix}
        c_j\, \mathcal{K}_{ij}\Lambda_{ij} \\
        c_i c_j\, \partial_k(\mathcal{K}_{ij}\Lambda_{ij}) \\
        c_i c_j \zeta_{kl}\, \partial_k \partial_l(\mathcal{K}_{ij}\Lambda_{ij})
    \end{pmatrix}.
    \label{eq:V_block}
\end{equation}
These centre derivatives are again closed form and reuse the Hermite polynomials already evaluated for $\Lambda_{ij}$ (Appendix~\ref{app:derivation}). For the quartic Hamiltonians and quadratic collapse operators considered in this work, all Hermite polynomials entering $T$ and $\bm V$ are at most of fourth order. Real parts and the Jacobian are applied as for $T$. Finally, $T$ does not depend on $\mathcal{L}_W$ and $\bm V$ is linear in the $\ell_\nu$, so that time-dependent Hamiltonians or collapse operators, such as those of the CNOT gate in Sec.~\ref{sec:cnot}, only change the coefficients in Eq.~\eqref{eq:Lambda_poly}.

\subsection{Equations of motion and cost}

The variational equation of motion Eq.~\eqref{eq:tdvp} may be solved by inverting the quantum geometric tensor to yield
\begin{equation}
    \dot{\bm\theta} = T^{-1} \bm V.
\end{equation}
This is then integrated with an explicit integrator to yield parameters $\bm \theta$. The tensor $T$, however, becomes nearly singular when Gaussians strongly overlap or carry vanishing weights. We therefore solve Eq.~\eqref{eq:tdvp} by adding a Tikhonov regularization~\cite{kress_tikhonov_1999, richings_quantum_2015, medvidovic_variational_2023},
\begin{equation}
    \dot{\bm\theta} = (T + \lambda I)^{-1} \cdot \bm V,
    \label{eq:eom_regularized}
\end{equation}
with $\lambda > 0$ (Appendix~\ref{app:implementation}). Assembling $T$ and $\bm V$ requires $\mathcal{O}(N_G^2)$ pair evaluations. With the parametrization used in this work, the number of parameters is $n_p \sim  \mathcal{O}(N_G M)$ and each pair costs $\mathcal{O}(M^2)$ from the size of the pair block~\eqref{eq:T_block}, so that the gradient costs $\mathcal{O}(N_G^2 M^2)$. By contrast, AD of the full double sum over pairs scales as $N_G^3$, since every parameter tangent is propagated through all $N_G^2$ pairs although only $\mathcal{O}(N_G)$ of them depend on it. A pairwise AD implementation removes this redundancy and shares the scaling of the analytical gradient, leaving a prefactor advantage that we quantify in Sec.~\ref{sec:scaling}.

\section{Numerical validation}\label{sec:numerics}

\begin{figure*}
    \centering
    \includegraphics[width=0.9\linewidth]{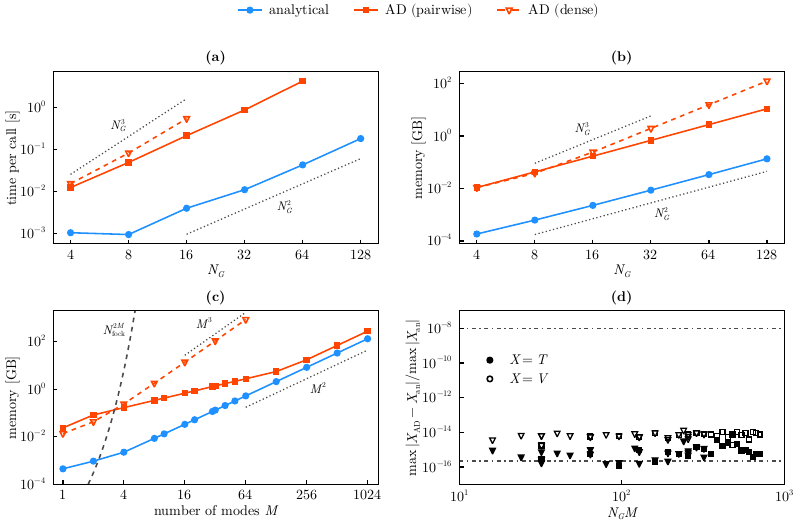}
    \caption{Computational cost of the analytical (blue), pairwise AD (red, squares), and dense AD (red, triangles) gradients. (a) Time per gradient evaluation in seconds and (b) Memory in GB with increasing $N_G$ for a chain of $M = 4$ sites. Both the analytical and pairwise AD scale quadratically, while dense AD scales as $N_G^3$. (c) Memory with increasing system size. Fock-space methods with cutoff $N_{\rm fock} = 12$ (dashed black line) are exponential in $M$. (d) Relative error between the analytical and AD gradients for $T$ (full points) and $\bm V$ (empty points) as a function of $N_G M \sim n_p$, roughly the number of parameters in the ansatz. The lower (upper) dot-dashed line corresponds to machine precision $10^{-16}$ (integrator tolerance $10^{-8}$). Both the dense (triangles) and pairwise (squares) AD gradients are compared. Both the analytical and AD gradients are built from the \texttt{JAX} library~\cite{bradbury_jax_2018}.}
    \label{fig:scaling}
\end{figure*}

\begin{figure*}
    \centering
    \includegraphics[width=0.9\linewidth]{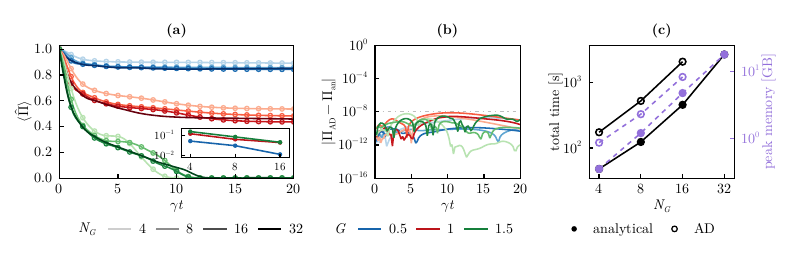}
    \caption{Dynamics of a $14 \times 14$ lattice of two-photon driven-dissipative Kerr oscillators. (a) Expectation value of the parity, Eq.~\eqref{eq:parity}, as a function of time. (Inset) Maximum of the absolute error over time with respect to the $N_G = 32$ analytical gradient simulation, as a function of $N_G$. (b) Absolute error between the analytical and AD gradients for $N_G = 4, \, 8,$ and $16$ as a function of time, with integrator tolerance ($10^{-8}$) as a dot-dashed line. (c) Total wall time (black) and memory (purple) as a function of $N_G$ for both analytical (full circles) and AD (empty circles) gradients. Parameters: $U / \gamma = 40.0$, $\Delta / \gamma = - 20.0$, $J / \gamma = 20.0$, $\eta / \gamma = 1.0$, $L_x = L_y = 14$, $z = 4$.}
    \label{fig:lattice_dynamics}
\end{figure*}

We now turn to a numerical validation of the analytical gradients and resulting equations of motion. In order to benchmark these results, we consider a lattice of $L_x \times L_y = M$ coupled parametric Kerr oscillators given, in the rotating-wave approximation (RWA), by the master equation~\cite{rota_quantum_2019}
\begin{equation}\label{eq:kerr_lattice_liouvillian}
    \mathcal{L} \dm = -\I [H, \dm] + \sum_j \left( \gamma \mathcal{D}[a_j]\dm + \eta \mathcal{D}[a_j^2]\dm \right),
\end{equation}
where
\begin{align}\label{eq:kerr_lattice}
    H =& \sum_j h_j - \frac{J}{z} \sum_{\expval{i,j}} \left( a_i^\dagger a_{j} + a_j^\dagger a_i\right) , \\
    h_j =& - \Delta a_j^\dagger a_j + \frac{U}{2} {a_j^\dagger}^2 a_j^2 + \frac{G}{2}{a_j^\dagger}^2 + \frac{G}{2}a_j^2,
\end{align}
with $\sum_{\expval{i,j}}$ a sum over nearest-neighbor sites (with periodic boundary conditions) with coordination number $z$. Each site hosts a bosonic mode $a_j$ with Hamiltonian $h_j$ where $\Delta$ is the detuning, $U$ the Kerr nonlinearity, and $G$ the strength of the two-photon drive. The two-photon loss rate is $\eta$, and the single-photon loss rate is $\gamma$, the natural scale of the system.

\subsection{Scaling}\label{sec:scaling}

We begin by focusing on a single gradient evaluation, comparing how the AD and analytical implementations' costs scale in both $N_G$ and the number of bosonic modes $M$. The results of a scaling analysis are shown in Fig.~\ref{fig:scaling} for a chain ($L_x = M$, $L_y = 1$) of parametric Kerr oscillators. In Fig.~\ref{fig:scaling}(a,b), we fix $M = 4$ and study the time per gradient and memory, respectively, as $N_G$ increases. It is clear that both implementations' time and memory scale quadratically in the number of Gaussians, and the analytical gradient is up to two orders of magnitude faster and cheaper than the AD implementation [Fig.~\ref{fig:scaling}(a) and (b), respectively]. This cost saving varies with the number of modes. In Fig.~\ref{fig:scaling}(c), we plot the memory as a function of the number of bosonic modes $M$ for fixed $N_G = 16$. The analytical gradient scales quadratically in $M$ while the dense AD gradient scales with the third power. The pairwise AD implementation, for its part, asymptotically scales quadratically. At scale, therefore, the computational efficiency gained from employing the analytical gradient Eqs.~\eqref{eq:T_block},~\eqref{eq:V_block} is simply a constant prefactor. Of course, both approaches outperform an exact Fock-space evolution, which scales exponentially in the number of modes. Finally, in Fig.~\ref{fig:scaling}(d) we numerically validate the analytical gradient by computing its difference with AD. The difference in $T$ and $\bm V$ is at most $10^{-14}$, consistent with machine precision and largely below typical integrator tolerances.



\subsection{Dynamics}

We now verify that the analytical gradients reproduce the correct dynamics over a full integration of Eq~\eqref{eq:tdvp}. For this, we set $L_x = L_y = 14$, for a total of $M = 196$ bosonic modes. In Fig.~\ref{fig:lattice_dynamics}(a), we plot the expectation of the parity operator,
\begin{equation}\label{eq:parity}
    \Pi = \exp\left(\I\pi \sum_{j = 1}^M a_j^\dagger a_j\right),
\end{equation}
as a function of time for various drive strengths $G / \gamma = 0.5, \, 1.0, \, 1.5$ (blue, red, and green lines, respectively). Simulations of this kind are necessary to capture the model's dissipative phase transition in $G$~\cite{rota_quantum_2019, finazzi_corner-space_2015}. In the inset, we plot the error (defined as the maximum error throughout time) of the different $N_G$ runs with respect to the largest considered $N_G = 32$ run, confirming its convergence. 
The difference in parity between analytical and AD gradients is compared in Fig.~\ref{fig:lattice_dynamics}(b) for $N_G = 4, \, 8, \, 16$, where it remains close to or below the integration tolerance $10^{-8}$. 
Finally, the total time and peak memory are plotted in Fig.~\ref{fig:lattice_dynamics}(c). The analytical gradient's cost at $N_G = 32$ is on par with that of the AD gradient at $N_G = 16$. 
The analytical gradient, therefore, provides a cheaper simulation at the same accuracy as AD or a more expressive ansatz at the same cost.
We note that Ref.~\cite{tosca_variational_2026} used $N_G = 16$ Gaussians for their $12 \times 12$ lattice simulation.

\section{Cat qubits}\label{sec:cats}

Having verified the validity of the analytical gradient with respect to its numerical counterpart, we now proceed with a family of applications illustrating the VMG ansatz's regimes of validity and limitations.
The strength of the VMG ansatz lies in its accurate description of Gaussian states and their quantum superpositions. A natural application is therefore the simulation of Schr\"odinger cat states, defined as
\begin{equation}\label{eq:cat_states}
    \ket{\mathcal{C}_{\pm}^\alpha} = \frac{\ket{\alpha} \pm \ket{-\alpha}}{\mathcal{N}_\pm^\alpha},
\end{equation}
with $\mathcal{N}_\pm^\alpha = ({2 \pm 2 e^{-2|\alpha|^2}})^{1/2}$ and $a\ket{\alpha} = \alpha \ket{\alpha}$. Note that $\ket{\mathcal{C}_+^\alpha}$ ($\ket{\mathcal{C}_-^\alpha}$) is a state of positive (negative) parity. The cat states form a logical basis with $\ket{\pm_x} = \ket{\mathcal{C}_{\pm}^\alpha}$ and $\ket{\pm_z} \propto \ket{+_x} \pm \ket{-_x}$. The computational basis states are approximately $\ket{\pm_z} \simeq \ket{\pm \alpha}$, up to a correction $\mathcal{O}(e^{-2 |\alpha|^2})$. 

The logical basis spanned by the cat states can be used to encode a qubit~\cite{putterman_hardware-efficient_2025}. These so-called cat qubits are of growing practical interest due to their noise-biased nature. Indeed, the cat qubit's bit-flip rate is exponentially suppressed in $|\alpha|^2$ while its phase-flip rate increases only linearly~\cite{mirrahimi_dynamically_2014, guillaud_quantum_2023, lescanne_exponential_2020, putterman_preserving_2025, putterman_hardware-efficient_2025}. Since this bias is more pronounced as $\bar n \simeq |\alpha|^2$ grows, accurate Hilbert-space simulations require large Fock-space cutoffs to adequately capture the relevant dynamics. Moreover, the small bit-flip rate $\Gamma_{\rm bf}$ requires simulations to be accurate to at least $\Gamma_{\rm bf} / \kappa_2$. The VMG approach presented herein is a natural candidate to address these issues. Indeed, the pure cat state $\dm_\pm^\alpha = \ket{\pm_x}\bra{\pm_x}$ is exactly represented by four complex-centred Gaussians.

In order to encode a qubit in this logical subspace, one must first stabilize the cat states Eq.~\eqref{eq:cat_states}. Two main paradigms exist for cat-qubit stabilization. The first is via dissipation, in which the qubit space is stabilized dynamically by the interplay of a two-photon drive and two-photon losses~\cite{mirrahimi_dynamically_2014, leghtas_confining_2015, lescanne_exponential_2020, putterman_preserving_2025, reglade_quantum_2024, putterman_hardware-efficient_2025}. The second is via Hamiltonian confinement, where instead the qubit states are the degenerate eigenstates of an effective Hamiltonian resulting from the driving field and the Kerr nonlinearity~\cite{puri_engineering_2017, puri_stabilized_2019, grimm_stabilization_2020}. In what follows, we will take the first approach and apply the variational phase-space approach to the so-called dissipative cat qubit, for which the accurate simulation of drive and dissipation is key to accurately predict the device properties. In particular, we simulate both the stabilization and bit-flip rates of large single- and two-mode cat qubit states.

\subsection{Single-mode cats}\label{sec:single_mode_cat}

\begin{figure*}
    \centering
    \includegraphics[width=0.9\linewidth]{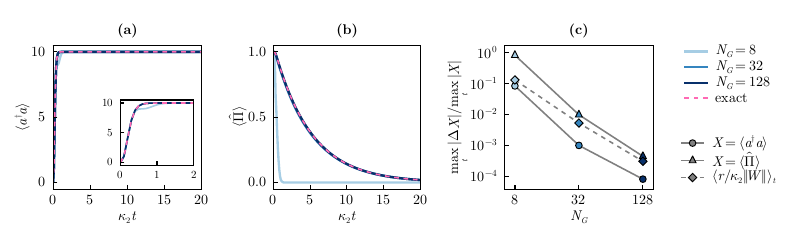}
    \caption{The dynamics of the single-mode cat, Eq.~\eqref{eq:single_mode_cat}. (a) Population as a function of time. (Inset) Same plot but zoomed-in at $t \in [0, 2] / \kappa_2$. (b) Parity as a function of time. (c) Relative error with respect to exact Fock space simulation ($N_a = 50$) of population (dots) and parity (triangles). The error decreases with increasing $N_G$, following the variational residual $r$ [Eq.~\eqref{eq:variational_residual}] which captures the accuracy of the variational dynamics. Parameters: $\varepsilon_2 / \kappa_2 = \I \bar n = 10 \I$, $\kappa_a / \kappa_2 = \kappa_\phi / \kappa_2 = 0.01$.}
    \label{fig:single_mode_cat}
\end{figure*}

A cat qubit can be realized with the Liouvillian
\begin{align}\label{eq:single_mode_cat}
    \mathcal{L}\dm =& -\I [H, \dm] + \kappa_a \mathcal{D}[a]\dm + \kappa_\phi \mathcal{D}[a^\dagger a]\dm + \kappa_2 \mathcal{D}[a^2]\dm, \\
    \label{eq:single_mode_cat_hamiltonian}
    H =& \frac{\varepsilon_2}{2} {a^\dagger}^2 + \frac{\varepsilon_2^*}{2} a^2,
\end{align}
where $\varepsilon_2$ is the two-photon drive strength, $\kappa_a$ the single-photon loss, $\kappa_\phi$ the dephasing noise, and $\kappa_2$ is a two-photon loss. While $\kappa_2$ is required to stabilize cats in the former regime, $\kappa_a$ and $\kappa_\phi$ are unwanted sources of phase- and bit-flip errors. 
In order to engineer the two-photon drive and dissipation needed for stabilization, the \textit{memory} mode $a$ is coupled to a second bosonic \textit{buffer} mode $b$ with an engineered two-photon exchange~\cite{mirrahimi_dynamically_2014,  guillaud_quantum_2023}. The buffer mode is typically a lossy resonator, and a simple model of the device can be obtained by tracing it out, leading to the Liouvillian Eq.~\eqref{eq:single_mode_cat}. In this section, we treat the cat as a single memory mode. We soon study the effect of the buffer mode on the dynamics of the cat state in the following Sec.~\ref{sec:two_mode_cat}.

For $\kappa_a = \kappa_\phi = 0$, Eq.~\eqref{eq:single_mode_cat} reduces to $\mathcal{L}\dm = \kappa_2 \mathcal{D}[a^2 - \alpha^2]\dm$, where $\alpha = \sqrt{- \I \varepsilon_2 / \kappa_2}$. The steady state subspace is thus spanned by $\{\ket{\mathcal{C}_+^\alpha}, \ket{\mathcal{C}_-^\alpha}\}$, and the cat is stabilized in the manifold spanned by these two states; an initially even (odd) state will reach the steady state $\ket{\mathcal{C}_+^\alpha}$ ($\ket{\mathcal{C}_-^\alpha}$). When $\kappa_a, \, \kappa_\phi > 0$, the cat may exhibit both phase- and bit-flip errors. The former can be captured by tracking the parity upon initializing in $\ket{\mathcal{C}_+^\alpha}$ and fitting $\expval{\Pi} = e^{- \Gamma_{\rm pf} t}$, while the latter is found by initializing the system in the state $\ket{\alpha}$ and fitting $\expval{a} \propto e^{- \Gamma_{\rm bf} t}$. Both rates can alternatively be calculated from the eigenvalues of the Liouvillian. 

In Figure~\ref{fig:single_mode_cat} we show the results of an even single-mode cat stabilization with $|\alpha|^2 = 10$, starting from an initial vacuum state $\dm(0) = \ket{n = 0}\bra{n = 0}$. The photon number [Fig.~\ref{fig:single_mode_cat}(a)] attains $\expval{a^\dagger a} = 10$ photons in the cavity in a time $t \sim \kappa_2^{-1}$. Figure~\ref{fig:single_mode_cat}(b) shows the state's parity decaying due to the parity-non-preserving $\kappa_a / \kappa_2 = 0.01$. The dynamics is exceptionally well-captured by the VMG ansatz already at $N_G = 32$, with the relative error decreasing by at least one order of magnitude for each quadrupling of $N_G$ [Fig.~\ref{fig:single_mode_cat}(c)]. The relative error of every considered quantity follows the variational residual $r$ of Eq.~\eqref{eq:variational_residual}.

\subsection{Two-mode cats}\label{sec:two_mode_cat}

\begin{figure*}
    \centering
    \includegraphics[width=0.9\linewidth]{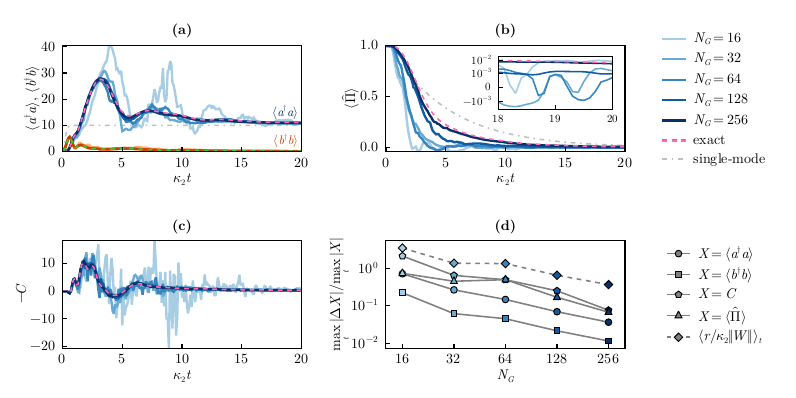}
    \caption{Stabilization of the two-mode cat qubit Eq~\eqref{eq:two_mode_cat_liouvillian}. (a) Population in the memory (blue) and buffer (orange) modes. (b) Expectation value of the parity Eq~\eqref{eq:parity} of the memory mode evaluated with the VMG at various $N_G$. (Inset) Same plot zoomed-in at $t \in [18, 20] / \kappa_2$. The exact Fock-space simulation with $N_a = 80$, $N_b = 25$ is plotted in dashed lines. (c) Intermode correlations $C(t)$ [Eq.~\eqref{eq:correlations}]. (d) Relative error of various observables and variational residual $r$ [Eq.~\eqref{eq:variational_residual}] versus $N_G$. Parameters: $g_2 / \kappa_2 = 0.6$ and $\kappa_b / \kappa_2 = 1.44$, $K_b / \kappa_2 = 1.0$, $\chi / \kappa_2 = 0.5$. Otherwise, same as for Fig.~\ref{fig:single_mode_cat}.}
    \label{fig:two_mode_cat}
\end{figure*}

\begin{figure*}
    \centering
    \includegraphics[width=0.9\linewidth]{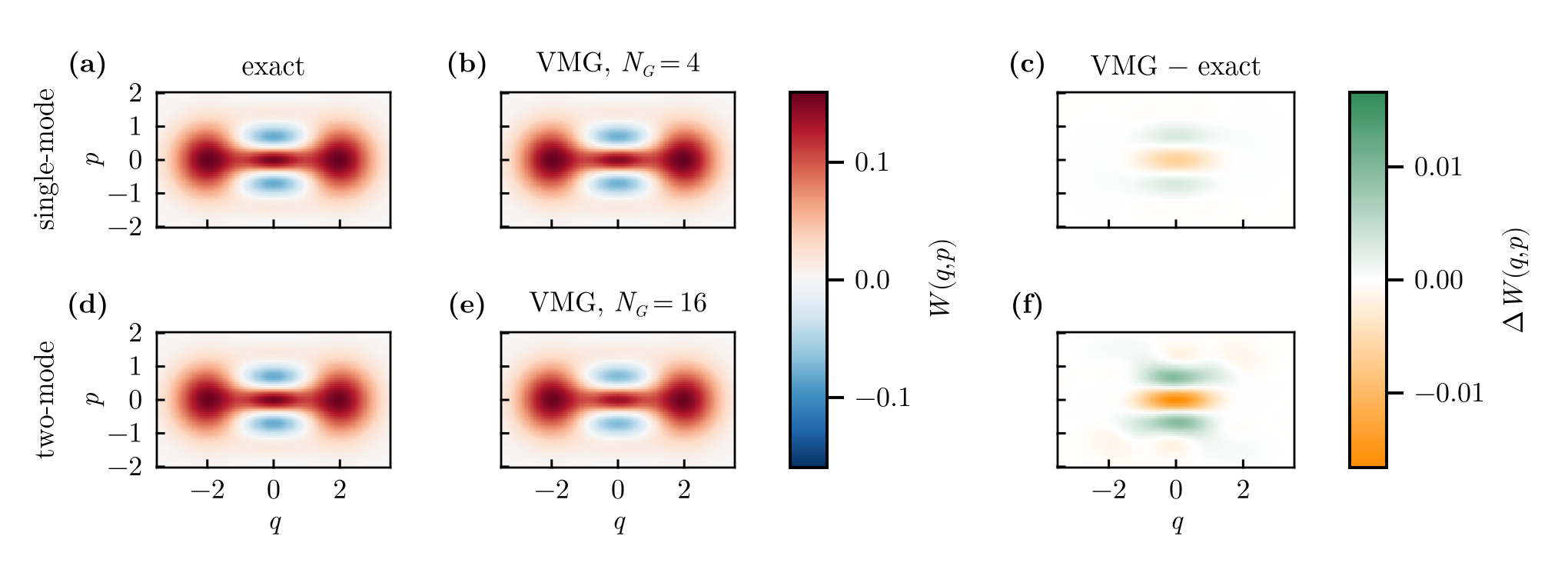}
    \caption{The Wigner function of the memory mode of the (top row) single- and (bottom row) two-mode cat states at time $t = 20 / \kappa_2$ obtained with the VMG ansatz compared to the exact solution. (a, d) Wigner function of the exact and (b, e) VMG-simulated cat state $\ket{\mathcal{C}_+^\alpha}$. (c, f) Difference between VMG and exact cat states' Wigner functions. Parameters are $\varepsilon_2 / \kappa_2 = 2\I $, otherwise the same as for Fig.~\ref{fig:two_mode_cat}.}
    \label{fig:wigner}
\end{figure*}

\begin{figure}
    \centering
    \includegraphics[width=0.9\linewidth]{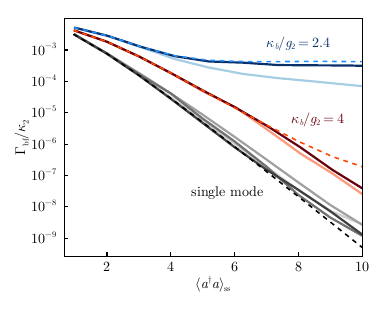}
    \caption{The bit-flip rate $\Gamma_{\rm bf}$ of the two-mode cat state Eq.~\eqref{eq:two_mode_cat_liouvillian} as a function of the population of the steady state $\expval{a^\dagger a}_{\rm ss}$. The VMG for $N_G = 128$ (transparent lines) and $N_G = 256$ (opaque lines) for $\kappa_b / g_2 = 2.4$ (blue) and $\kappa_b / g_2 = 4$ (red) are compared to the exact rates (dashed lines) and the single-mode cat (black lines, $N_G = 2, \, 4, \, 8, \, 16$). The photon number is swept by varying $\varepsilon_b$ from Eq.~\eqref{eq:cat_relations} with $\varepsilon_2 / \kappa_2 = \I \bar n$. Parameters: for $\kappa_b / g_2 = 4$, $g_2 / \kappa_2 = 1$ and $\kappa_b / \kappa_2 = 4$; for $\kappa_b / g_2 = 2.4$, $g_2 / \kappa_2 = 0.6$ and $\kappa_b / \kappa_2 = 1.44$. Otherwise, same as for Fig.~\ref{fig:two_mode_cat}.}
    \label{fig:bitflip}
\end{figure}

We now consider the full two-mode system consisting of both the memory mode $a$ and an additional lossy buffer resonator $b$.
The Liouvillian of this two-mode cat is given by~\cite{ferrari_bit_2026}
\begin{align}\label{eq:two_mode_cat_liouvillian}
    \mathcal{L}\dm = -\I[H, \dm] + \kappa_b \mathcal{D}[b]\dm + \kappa_a \mathcal{D}[a]\dm + \kappa_\phi \mathcal{D}[a^\dagger a]\dm,
\end{align}
where
\begin{equation}\label{eq:two_mode_cat}
    \begin{aligned}
        H =& g_2 {a^\dagger}^2 b + g_2^*  a^2 b^\dagger + (\varepsilon_b b^\dagger + \varepsilon_b^* b) \\
        &+ \frac{K_b}{2} {b^\dagger}^2 b ^ 2 + \chi a^\dagger a b^\dagger b.
    \end{aligned}
\end{equation}
The above Hamiltonian includes a two-photon exchange interaction of strength $g_2$ and single-photon drive on the buffer $\varepsilon_b$, along with a Kerr nonlinearity on the buffer $K_b$ and a cross-Kerr coupling with strength $\chi$, both of which arise from experimental imperfections~\cite{reglade_quantum_2024} or dynamically activated processes~\cite{carde_flux-pump-induced_2025}. We ignore the nonlinearity of the memory mode. In the limit $\kappa_b \to \infty$, the buffer mode may be adiabatically eliminated to yield the effective single-mode picture described by Eqs.~\eqref{eq:single_mode_cat},~\eqref{eq:single_mode_cat_hamiltonian}. The parameters of the two pictures are then related through
\begin{equation}\label{eq:cat_relations}
   \kappa_2 = \frac{4 |g_2|^2}{\kappa_b}, \qquad \varepsilon_2 = \frac{-4\I g_2 \varepsilon_b}{\kappa_b}.
\end{equation}

The adiabatic elimination one employs to recover Eq.~\eqref{eq:single_mode_cat} from Eq.~\eqref{eq:two_mode_cat} rests upon $\kappa_b  \gg g_2 \sqrt{\bar n}$\footnote{This can be reasoned by comparing the timescale of the buffer dissipation to that of the cat stabilization, requiring $\kappa_b \gg \kappa_2 \bar n$ and plugging in $\kappa_2$ from Eq.~\eqref{eq:cat_relations}.}. This regime, however, limits the size of the cat since $\bar n \ll (\kappa_b / g_2)^2$. It may therefore be desirable to stabilize a cat away from the adiabatic limit, in a regime where $g_2 \sim \kappa_b$, in order to attain a larger $\bar n$. In Fig.~\ref{fig:two_mode_cat}(a-b), we show the dynamics of the stabilization with a buffer mode of an even cat at $\bar n = 10$ with $\kappa_b / g_2 = 2.4$, well outside the adiabatic limit. Whereas the single-mode stabilization dynamics converged already with $N_G = 32$, the two-mode cat here requires $N_G = 128$ to attain a relative error below $10^{-1}$ in $\expval{a^\dagger a}$ [Fig.~\ref{fig:two_mode_cat}(d)]. We stress that the reduced cost brought on by the analytical gradients allows us to comfortably reach $N_G = 256$ at roughly the same cost as AD at $N_G = 64$ [Fig.~\ref{fig:scaling}, $M = 2$]. 


The increase in $N_G$ relative to the single-mode cat is not simply a consequence of adding a second mode. While the joint Wigner function of $M$ uncorrelated modes is a product of $M$ single-mode functions---causing the required number of Gaussians in a flat sum ansatz to multiply across non-Gaussian modes---the buffer mode in the adiabatic limit remains close to the vacuum and contributes negligible additional $N_G$. 
Away from the adiabatic limit, however, the two modes develop strong non-Gaussian inter-mode correlations, led by the third-order connected cumulant entering the equation of motion for $\expval{a^\dagger a}$,
\begin{equation}\label{eq:correlations}
    C(t) = - 2 \operatorname{Im} \left( \expval{a^2 b^\dagger} - \expval{a^2}\expval{b^\dagger} \right),
\end{equation}
as well as higher-order correlations induced by the buffer self-Kerr and cross-Kerr nonlinearities. Because each multimode Gaussian can only carry linear inter-mode correlations, which in turn vanish due to parity symmetry, resolving $C(t)$ requires superposing many Gaussians. The intermode correlations $C(t)$ are plotted as a function of time in Fig.~\ref{fig:two_mode_cat}(c). Although $C(t)$ is small at $t = 0$ and in the steady state, it is large in the transient period when the buffer is populated. 

We stress that the VMG ansatz is fully capable of accurately (and for ideal cat states, \textit{exactly}) representing non-Gaussian states, as demonstrated for the single-mode cat in Sec.~\ref{sec:single_mode_cat}; here, it is specifically non-Gaussian \textit{correlations} between modes driving the growth of $N_G$. The difference in the ansatz's expressivity for single- and two-mode cats is summarized in Fig.~\ref{fig:wigner}, where already at $\bar n = 2$ a single-mode cat is more accurately described by a VMG ansatz with $N_G = 4$ than a two-mode cat is with $N_G = 16$.

Recently, it was shown that the combination of non-adiabaticity $\kappa_b / g_2 \sim 1$, cross-Kerr coupling $\chi > 0$, and dephasing $\kappa_\phi > 0$ is responsible for the observed saturation of the bit-flip time~\cite{ferrari_bit_2026, ferrari_bit_2026-1}. There, convergence of Fock-space results was verified up to $N_a = 80$ and $N_b = 25$. The bit-flip rate was extracted from diagonalizing the Liouvillian, taking advantage of the weak symmetry to extract $\Gamma_{\rm bf}$ as minus the real part of the odd parity sector's eigenvalue of smallest modulus. We follow this procedure with Eq.~\eqref{eq:two_mode_cat_liouvillian} for our exact Fock-space results.

The bit-flip rate $\Gamma_{\rm bf}$ is plotted in Fig.~\ref{fig:bitflip} for various configurations and $N_G \le 256$. For the VMG results, we instead extract $\Gamma_{\rm bf}$ from the dynamics, fitting $\expval{a} \propto e^{- \Gamma_{\rm bf} t}$ with an initial state $\ket{\alpha}$. In the nonadiabatic regime $\kappa_b / g_2 = 2.4$, $\Gamma_{\rm bf}$ saturates at $\expval{a^\dagger a}_{\rm ss} \simeq 5$. For $\kappa_b / g_2 = 4$, $\Gamma_{\rm bf}$ instead decreases exponentially with the size of the cat, as expected from the single-mode case. In both two-mode cases, once again, a large $N_G$ is required to accurately capture the dynamics. 


\subsection{CNOT gate}\label{sec:cnot}

\begin{figure*}
    \centering
    \includegraphics[width=0.9\linewidth]{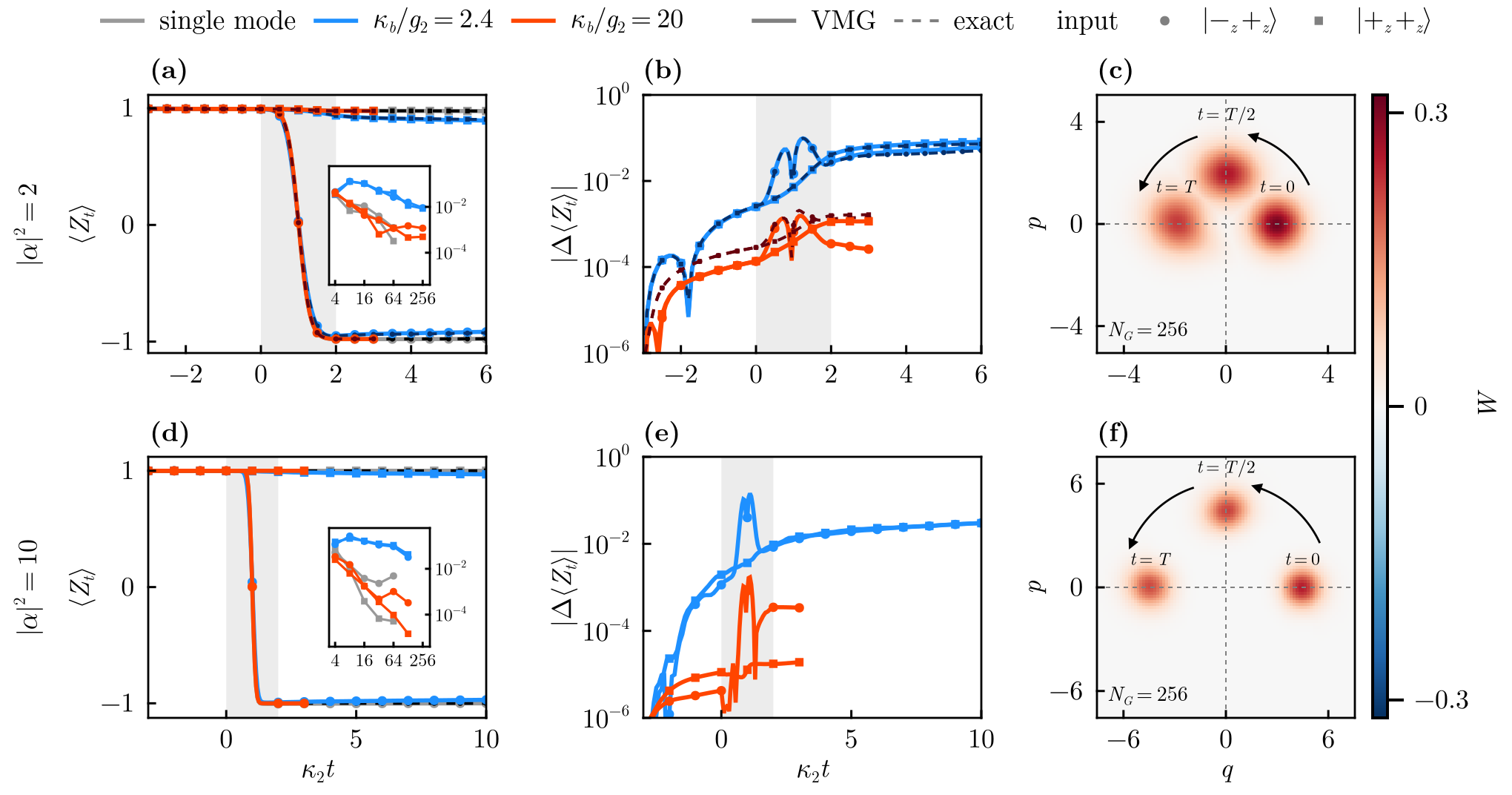}
    \caption{The CNOT gate between two two-mode cat qubits. (a) Target expectation value $\expval{Z_t}$ as a function of time for two-mode adiabatic (red curves, $\kappa_b / g_2 = 20$), nonadiabatic (blue curves, $\kappa_b / g_2 = 2.4$), and single-mode (grey lines) cats with the control initially in $\ket{\pm_z}$ (squares and dots, respectively). The cat size is $\bar n = 2$. (Inset) Maximum over time of the absolute error of VMG with respect to the exact simulation versus $N_G$. (b) Difference between single- and two-mode simulations, $|\Delta \expval{Z_t}| = |\expval{Z_t} - \expval{Z_t}_{\rm single}|$ versus time. (c) Wigner function of the target state when the control is in $\ket{-_z}$ in the nonadiabatic regime. (d-f) Idem for the large cat $\bar n = 10$. For $\bar n = 10$, convergence is instead measured relative to the VMG simulation with $N_G = 256$. Parameters: for adiabatic regime, $g_2 / \kappa_2 = 5$, $\kappa_b / \kappa_2 = 100$; for each cat, $\varepsilon_2 / \kappa_2 = \I \bar n $ ($\bar n = 2, \, 10$). Parameters are otherwise the same as for Fig.~\ref{fig:two_mode_cat}.}
    \label{fig:cnot}
\end{figure*}

In order to make use of cat qubits for computation, it is necessary to realize an entangling gate between two cat qubits~\cite{guillaud_repetition_2019}. Here, we consider the CNOT gate. Aside from the merits of its implementation alone, the CNOT gate is crucial to realize repetition cat codes. Indeed, the promise of cat qubits is that their noise bias would allow for simple one-dimensional repetition codes instead of two-dimensional surface codes~\cite{guillaud_quantum_2023, putterman_hardware-efficient_2025}. In order to assess this advantage and simulate these codes, therefore, one must first implement a CNOT gate, which acts on the control--target computational basis as
\begin{equation}\label{eq:cnot}
    \mathrm{CNOT} = \ketbra{\alpha} \otimes I_\alpha + \ketbra{-\alpha} \otimes X_\alpha.
\end{equation}
The logical operators on the target cat are $I_\alpha = \ketbra{\alpha} + \ketbra{-\alpha}$ and $X_\alpha = \ketbra{\alpha}{-\alpha} + \ketbra{-\alpha}{\alpha}$. In the single-mode picture, let $a_c$ ($a_t$) be the control (target) mode. Then, Eq.~\eqref{eq:cnot} is realized through the following Liouvillian~\cite{guillaud_repetition_2019}:
\begin{equation}\label{eq:cnot_liouvillian}
    \mathcal{L}\dm = -\I [H_{\rm fb}, \dm] + \kappa_2 \mathcal{D}[a_c^2 - \alpha^2]\dm + \kappa_2 \mathcal{D}[L_t(t)]\dm,
\end{equation}
with the target jump operator
\begin{equation}
    L_t(t) = a_t^2 + c_a(t) a_c + c(t),
\end{equation}
and feed-forward Hamiltonian $H_{\rm fb} =  [({a_c - \alpha}) (a_t^\dagger a_t - \bar n) \pi / 4\alpha T + \mathrm{h.c.}]$, where ``$\mathrm{h.c.}$'' denotes the Hermitian conjugate. The time-dependent coefficients are
\begin{equation}\label{eq:cnot_coefficients}
    c_a(t) = - \frac{\alpha}{2} (1 - e^{2\pi i t / T}), \quad c(t) = - \frac{\bar n}{2} (1 + e^{2\pi i t / T}).
\end{equation}

The two-mode implementation is a straightforward modification of the two-photon drive and dissipation of Eq.~\eqref{eq:two_mode_cat}. We provide the details of the derivation in Appendix~\ref{app:two_mode_cnot}, and present only the Hamiltonian~\cite{guillaud_repetition_2019}
\begin{equation}\label{eq:two_mode_cnot}
    \begin{aligned}
        H =& H_c + H_t + \varepsilon_{b, c} (b_c + b_c^\dagger) \\
        &+ [g_2 (c_a(t)a_c + c(t))b_t^\dagger + \mathrm{h.c.}] + H_{\rm fb},
    \end{aligned}
\end{equation}
where $\varepsilon_{b, c} = - g_2 \bar n$, $H_{c}$ ($H_t$) is Eq.~\eqref{eq:two_mode_cat} for the control (target) modes without the buffer drive. The CNOT is then realized with the usual jump operators $\sqrt{\kappa_b} b_j$, $\sqrt{\kappa_a} a_j$, and $\sqrt{\kappa_\phi} a_j^\dagger a_j$ ($j = c, t$). 
The simulation of the two-mode CNOT gate requires simulating four modes, all with potentially large Fock-space cutoffs. This renders large $\alpha$ simulations in the nonadiabatic regime prohibitively expensive to simulate in Fock space. 

In Fig.~\ref{fig:cnot}, we simulate the CNOT gate with the VMG for both a small [$\bar n = 2$, Fig.~\ref{fig:cnot}(a-c)] and large [$\bar n = 10$, Fig.~\ref{fig:cnot}(d-f)] cat. For the regimes $\kappa_b / g_2 = 2.4$ and $\kappa_b / g_2 = 20$, we plot the target state expectation value $\expval{Z_t}$ as a function of time in Fig.~\ref{fig:cnot}(a, d). The qubit is left to idle from $t = -3 / \kappa_2$ to $t= 0$, whereupon the CNOT is applied for a duration of time $t_{\rm CNOT} = 2 / \kappa_2$, and the qubit is left to idle until $t = 3 / \kappa_2$ (for $\kappa_b / g_2 = 20$). For the nonadiabatic regime, the qubit is left to idle until $t = 6/ \kappa_2$ for the small cat and $t = 10 / \kappa_2$ for the large cat. When the control is in $\ket{+_z}$, the target remains in its initial state and the deviation from the expected $\expval{Z_t} = 1$ is due to photon losses, dephasing, and buffer and cross-Kerr nonlinearities. A control initially in $\ket{-_z}$ flips the target qubit, $\expval{Z_t} = -1$. Since this system's exact simulation for $\bar n = 10$ is out of reach, we plot in Fig.~\ref{fig:cnot}(d, inset) the convergence with respect to the $N_G = 256$ simulation which was shown in Fig.~\ref{fig:two_mode_cat}(c) to adequately capture the non-Gaussian correlations of a two-mode cat.

In Fig.~\ref{fig:cnot}(b, e), the error between the exact single-mode and $N_G = 256$ two-mode expectation values is plotted versus time. The adiabatic regime is in good agreement with the single-mode simulations, while the nonadiabatic regime deviates strongly from its predictions. The Wigner function of the target state during the gate application from $t = 0$ to $t = 2 / \kappa_2$ with a control in $\ket{-_z}$ is shown in Fig.~\ref{fig:cnot}(c, f). The target initially in $\ket{+_z} \simeq \ket{\alpha}$ leaves the code space spanned by $\{\ket{\pm_z}\}$ to reach $\ket{-_z} = \ket{-\alpha}$, as expected.


Finally, we note that a simulation of two large, nonadiabatic two-mode cat states in Fock space would require $N_a\simeq 80$ and $N_b \simeq 25 $ for both the control and target modes, leading to a vectorized Liouvillian of size $\dim \mathsf{L} \simeq 1.6 \times 10^{13}$. The VMG method presents a viable alternative provided the non-Gaussian correlations and number of cat modes allow for a small enough $N_G$.

\section{Adaptive dynamics}\label{sec:adaptive}

\begin{figure*}
    \centering
    \includegraphics[width=0.9\linewidth]{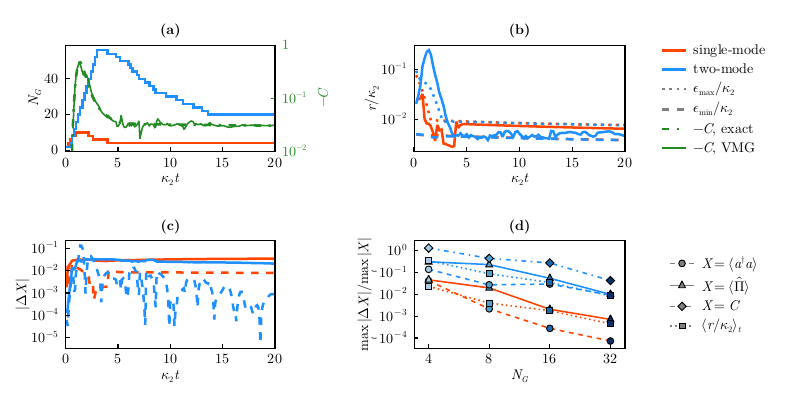}
    \caption{Adaptive variational dynamics of the two-mode even cat state stabilization. (a) $N_G$ for single- (red) and two-mode (blue) cats and $C(t)$ [Eq.~\eqref{eq:correlations}] versus time. (b) Variational residual $r$ versus time. The tolerances are $\epsilon_{\rm max}=\max(0.05\,\|\mathcal {L}_W W_{\bm\theta}\|,\,0.01 \, \kappa_2\|W_{\bm\theta}\|)$ and $\epsilon_{\rm min} = 0.005 \kappa_2 ||W||$. (c) Absolute error of various observables. (d) $r$ and relative error of observables in fixed-$N_G$ simulations versus $N_G$. The parameters are $\varepsilon_2 / \kappa_2 = 2\I$, $\kappa_b / g_2 = 4$, otherwise the same as in Fig.~\ref{fig:two_mode_cat}.}
    \label{fig:adaptive}
\end{figure*}

We conclude this study by presenting an adaptive method for the variational dynamics in phase space. Adaptive methods present many advantages over fixed-parameter simulations. First, the number of variational parameters is adaptively varied along the dynamics, so as to keep the error of the variational ansatz constant without overparametrization. Second, adapting the number of parameters may also lead to increased stability by avoiding spurious singularities caused by the rank-deficiency of $T$~\cite{lubich_projector-splitting_2014}. Third, as already discussed in Sec.~\ref{sec:tdvp}, the adaptive criterion provides a measure of the ansatz's expressivity and certifies its error. The downside is the added cost of computing this criterion, though the reduced number of parameters typically outweighs this additional cost.

Within the setting of the VMG ansatz, we propose an adaptive variational method that adds or removes a Gaussian from the VMG ansatz~\eqref{eq:vmg_ansatz}. It is implemented as follows. Let us define two tolerance thresholds $\epsilon_{\rm max}$ and $\epsilon_{\rm min}$. At a given time $t$, the variational residual $r$ is computed from Eq.~\eqref{eq:variational_residual}. If $r > \epsilon_{\rm max}$, then one Gaussian $\tilde G$ of zero weight $\tilde c = 0$ is added to the ansatz Eq.~\eqref{eq:vmg_ansatz}. Its centre and covariance are chosen so as to minimize $\tilde r$, the variational residual computed with the additional Gaussian. Conversely, a Gaussian is removed if $r < \epsilon_{\rm min}$. The new parameters $\bm \theta^\prime$ of the Wigner function $W^\prime_{\bm \theta^\prime}$ with $N_G - 1$ Gaussians are determined by minimizing $r^\prime$, the residual computed from the state with a removed Gaussian. In this work, we perform the optimizations of $\tilde r$ and $r^\prime$ numerically with L-BFGS-B~\cite{byrd_limited_1995}, once again leveraging the analytical structure of the Gaussian ansatz to derive analytical gradients. If $\epsilon_{\rm min} \le r \le \epsilon_{\rm max}$, the number of Gaussians is unchanged. The adaptive method, as with all other numerical tools used herein, is available at Ref.~\cite{goutte_vamos_2026}.

The stabilization of the cat state, Eq.~\eqref{eq:two_mode_cat_liouvillian}, is an ideal testbed for the adaptive VMG ansatz. Indeed, at $t = 0$ the state is in the vacuum and described by a single Gaussian. The stabilized cat state Eq.~\eqref{eq:cat_states}, as previously stated, is also exactly captured by a sum of four complex-centred Gaussians~\cite{bourassa_fast_2021, walschaers_non-gaussian_2021}. In the transient dynamics, however, non-Gaussian correlations may increase the number of Gaussians $N_G$ needed to accurately describe the dynamics. 

In Fig.~\ref{fig:adaptive}(a), we track the number of Gaussians required to capture the dynamics with the tolerances $\epsilon_{\rm max}=\max(0.05\,\|\mathcal {L}_W W_{\bm\theta}\|,\,0.01 \, \kappa_2\|W_{\bm\theta}\|)$ and $\epsilon_{\rm min} = 0.005 \kappa_2 ||W||$ for the single- and two-mode cat stabilization. The increase and decrease of $N_G$ tracks the correlations of the intermode coupling, Eq.~\eqref{eq:correlations}, shown for both the exact and adaptive VMG dynamics. All terms proportional to $\expval{a}$ in the equation of motion for $\expval{a^\dagger a}$ are null due to the weak parity symmetry of the Liouvillian, such that $C(t)$ defined in Eq.~\eqref{eq:correlations} is the leading-order term. In Fig.~\ref{fig:adaptive}(b), we compare the adaptive criterion $r$ to the imposed tolerances $\epsilon_{\rm max}$ and $\epsilon_{\rm min}$. The residual $r$ stays below $\epsilon_{\rm max}$ and above $\epsilon_{\rm min}$ aside from an early transient period. Likewise, the error in the observables $\expval{a^\dagger a}$ and $\expval{\Pi}$ is controlled, as shown in Fig.~\ref{fig:adaptive}(c). Finally, in Fig.~\ref{fig:adaptive}(d) we plot the relative error of photon number and parity alongside $r$ at fixed $N_G$, comparing all three to the maximum error over time in $C(t)$. All quantities are reduced as $N_G$ increases, showcasing the controlled expressivity of the ansatz.



\section{Conclusion}\label{sec:conclusion}

We have presented a fully analytical and adaptive variational dynamics of open quantum systems in phase space based on a multi-Gaussian ansatz, building on the work of Ref.~\cite{tosca_variational_2026}. We numerically validate the gradients to within machine precision and report the advantage at scale: both the analytical and (pairwise) AD gradients scale as $\mathcal{O}(N_G^2 M^2)$ in time and memory, but the prefactors differ significantly, with the analytical gradients resulting in a large computational advantage. At $M = 4$ bosonic modes, this advantage translates to a reduction in computational cost of two orders of magnitude. Conversely, it allows for a more expressive ansatz at fixed cost.
We then apply the VMG ansatz to the simulation of the dynamics of the dissipatively stabilized Schrödinger cat qubit, both within the effective single-mode description and in the more accurate two-mode description including the buffer resonator. The VMG ansatz succeeds in accurately simulating the device up to large cat size and in the strongly nonadiabatic regime characterized by large non-Gaussian correlations, and correctly predicts features such as the saturation of the bit-flip time at large two-photon drive, which is known to be closely connected to the onset of chaotic behavior~\cite{ferrari_bit_2026}. The VMG approach is also accurate in simulating the CNOT protocol in a setting with four coupled modes and up to large cat size. Finally, we presented an adaptive-$N_G$ variational dynamics with $r$, the variational residual, as a control parameter. For the two-mode cat stabilization, the rank follows the non-Gaussian correlations, confirming the fixed-$N_G$ analysis. The controlled nature and versatility of the VMG description of cat-qubit devices make this method an efficient tool to assist the design and the calibration of cat-qubit and other circuit-QED devices. 

Simulating open quantum systems in phase space is a promising alternative to the usual Hilbert space methods, and a rich variety of future directions follow naturally from the present work. For instance, it may be possible to combine this ansatz with a Tensor Network parametrization~\cite{weimer_simulation_2021, orus_tensor_2019}, or one which preserves positivity of the density matrix by construction~\cite{werner_positive_2016}.
More generally, the variational method, combined with the closed-form calculation of gradients, holds great potential and offers numerous opportunities for extension to other special functions that could enhance expressivity. To facilitate reproduction and encourage broader use, a version of the code used to produce these results is publicly available~\cite{goutte_vamos_2026}.

\begin{acknowledgments}
We thank Filippo Ferrari for enlightening discussions. The authors gratefully acknowledge support from the Swiss National Science Foundation through Projects No. 200020\_215172, 200021-227992, and 20QU-1\_215928 and from NCCR SPIN (grant number 225153).
\end{acknowledgments}

\section*{Author contributions}
All authors contributed equally to this work. Generative AI tools (Claude Opus 5.5) were used to write high-performance scientific code and proofread the manuscript. The original ideas behind the main results are the authors' own. All AI-generated material was diligently reviewed by the authors, who take full responsibility for the content of this work and attached numerical libraries. 

\newpage
\onecolumn
\appendix 

\section{Phase-space formulation of quantum mechanics}
\label{app:phase_space}

In the phase-space formulation of quantum mechanics, operators are in one-to-one correspondence with functions of the quadratures $\bm\xi = (\bm q, \bm p)$~\cite{polkovnikov_phase_2010}. To any operator $\hat O$\footnote{The hat is included here to stress the operator nature of $\hat O$. We omit it in the remainder of the work.} we associate its Weyl symbol
\begin{equation}
    O_W(\bm q, \bm p) = \int d\bm y \left\langle \bm q - \frac{\bm y}{2}\middle| \hat O \middle| \bm q + \frac{\bm y}{2} \right\rangle e^{\mathrm{i}\bm p\cdot\bm y},
    \label{app:weyl_symbol}
\end{equation}
where $\hbar = 1$ as in the main text. For the ladder operators, for instance, $(\hat a_j)_W = (q_j + \mathrm{i}p_j)/\sqrt{2}$ and $(\hat a_j^\dagger \hat a_j)_W = (q_j^2 + p_j^2 - 1)/2$.

The Wigner function of Eq.~\eqref{eq:wigner} is, up to normalization, the Weyl symbol of the density matrix, $W = \rho_W/(2\pi)^M$. It integrates to $\mathrm{Tr}\,\rho = 1$, and expectation values are obtained by averaging the corresponding Weyl symbol over it,
\begin{equation}
    \langle \hat O \rangle = \mathrm{Tr}(\hat \dm \hat O) = \int d^{2M}\bm\xi \, W(\bm\xi) O_W(\bm\xi).
    \label{app:expectation}
\end{equation}
Taking $\hat O$ to be a second density matrix gives $\mathrm{Tr}(\rho_1\rho_2) = \int d\lambda\, W_1 W_2$, which leads to the measure $d\lambda = (2\pi)^M d^{2M}\bm\xi$ in Eq.~\eqref{eq:T}.

To describe the dynamics, we need the Weyl symbol of a commutator. The Weyl symbol of a product of operators is the star product of the individual symbols, $(\hat A\hat B)_W = A_W \star B_W$, where
\begin{equation}
    A_W \star B_W = A_W \exp\!\left[\frac{\mathrm{i}}{2}\sum_{j=1}^M \left(\overleftarrow{\partial}_{q_j}\overrightarrow{\partial}_{p_j} - \overleftarrow{\partial}_{p_j}\overrightarrow{\partial}_{q_j}\right)\right] B_W,
    \label{app:star_product}
\end{equation}
and the arrows indicate on which symbol each derivative acts. The commutator $-\mathrm{i}[\hat A, \hat B]$ then maps onto the Moyal bracket
\begin{equation}
    \{A_W, B_W\}_{\rm MB} = -\mathrm{i}\left(A_W \star B_W - B_W \star A_W\right).
    \label{app:moyal}
\end{equation}
Expanding the exponential, its leading term is the Poisson bracket, and the remaining terms, of order $\hbar^2$ and higher once $\hbar$ is restored, are those neglected in the truncated Wigner approximation of Sec.~\ref{sec:tdvp}.

Applying these rules to the Lindblad equation~\eqref{eq:lindblad}, the commutator is replaced by the Moyal bracket, the operators by their Weyl symbols, and the density matrix by the Wigner function. This yields the phase-space master equation~\eqref{eq:wigner_eom} with
\begin{equation}
    \begin{aligned}
        \mathcal{L}_W W ={}& \{H_W, W\}_{\rm MB} + \sum_k \Big[ L_{k,W} \star W \star L_{k,W}^* \\
        &- \tfrac{1}{2}(L_k^\dagger L_k)_W \star W - \tfrac{1}{2} W \star (L_k^\dagger L_k)_W \Big],
    \end{aligned}
    \label{app:L_W}
\end{equation}
where the term in brackets is $\mathcal{D}_W[\hat L_k]W$ and we have used $(\hat L_k^\dagger)_W = L_{k,W}^*$.

Since $H$ and the $L_k$ are polynomials in the ladder operators, their Weyl symbols are polynomials in $\bm\xi$, the exponential in Eq.~\eqref{app:star_product} truncates, and $\mathcal{L}_W$ is a differential operator of finite order with polynomial coefficients. For instance, single-photon loss gives
\begin{equation}
    \mathcal{D}_W[\hat a_j]W = \tfrac{1}{2}\big[\partial_{q_j}(q_j W) + \partial_{p_j}(p_j W)\big] + \tfrac{1}{4}\big(\partial_{q_j}^2 + \partial_{p_j}^2\big)W,
    \label{app:D_W_loss}
\end{equation}
a drift towards the origin together with the diffusion of vacuum fluctuations. The Kerr nonlinearity and two-photon loss instead generate third-order derivatives, which encode the non-classical dynamics. The explicit form of $\mathcal{L}_W$ for the Liouvillian of Eq.~\eqref{eq:kerr_lattice_liouvillian} is given in, e.g., Ref.~\cite{tosca_variational_2026}.

\section{Derivation of the analytical gradient}
\label{app:derivation}

We detail the derivation of the pair blocks of Sec.~\ref{sec:analytic_gradients}. As there, we set $c_i = 1$ and work with complex Gaussians, restoring the weights and the real parts at the end. The Gaussians of Eq.~\eqref{eq:gaussian} are normalized as probability densities, $\int d^{2M}\bm\xi\, \mathcal{N} = 1$, while overlaps are taken with the Hilbert--Schmidt measure $d\lambda = (2\pi)^M d^{2M}\bm\xi$.

\subsection{Pair overlap}
\label{app:overlap_hermite}

Consider a left Gaussian $\mathcal{N}(\bm\xi; \bm z, A)$ and a right Gaussian $\mathcal{N}(\bm\xi; \bm w, B)$, with complex centres and real positive-definite covariances. Completing the square allows one to write the product again as a Gaussian,
\begin{equation}
    \mathcal{N}(\bm\xi; \bm z, A)\, \mathcal{N}(\bm\xi; \bm w, B) = \frac{\mathcal{K}(\bm z, A; \bm w, B)}{(2\pi)^M}\, \mathcal{N}(\bm\xi; \bm m, C),
    \label{app:overlap_kernel}
\end{equation}
with covariance $C = APB$ and centre $\bm m = \bm w + B\bm u = \bm z - A\bm u$, where $\bm\delta = \bm z - \bm w$, $P = (A + B)^{-1}$ and $\bm u = P\bm\delta$. The amplitude is
\begin{equation}
    \mathcal{K}(\bm z, A; \bm w, B) = \frac{e^{-\frac{1}{2}\bm\delta^\top P \bm\delta}}{\sqrt{\det(A + B)}}.
\end{equation}
The factor $(2\pi)^{-M}$ cancels that of the measure, so that integrating Eq.~\eqref{app:overlap_kernel} over $d\lambda$ gives the pair overlap~\eqref{eq:pair_overlap}, with $A = \Sigma_i$ and $B = \Sigma_j$.

\subsection{Quantum geometric tensor}
\label{app:derivation_T}

By Eqs.~\eqref{eq:T_pair} and~\eqref{eq:heat_identity}, every entry of $T$ is a derivative of $\mathcal{K}_{ij}$ with respect to $\bm\delta$, of order two to four. Differentiating Eq.~\eqref{eq:pair_overlap} with respect to the components $\delta_k$ ($k = 1, \dots, 2M$), and using $\partial_{\delta_k} u_l = P_{kl}$, gives (for the first three derivatives)
\begin{equation}
    \begin{aligned}
        \partial_{\delta_k}\mathcal{K}_{ij} &= -u_k\, \mathcal{K}_{ij}, \\
        \partial_{\delta_k}\partial_{\delta_l}\mathcal{K}_{ij} &= (u_k u_l - P_{kl})\, \mathcal{K}_{ij}, \\
        \partial_{\delta_k}\partial_{\delta_l}\partial_{\delta_m}\mathcal{K}_{ij} &= (-u_k u_l u_m + P_{kl} u_m \\
        &\qquad + P_{km} u_l + P_{lm} u_k)\, \mathcal{K}_{ij}.
    \end{aligned}
\end{equation}
Each new derivative $\partial_{\delta_k}$ either acts on the exponential, bringing down a factor $-u_k$, or on a factor $u_l$ already present, turning it into $P_{kl}$. In the notation of Eq.~\eqref{eq:delta_derivs}, this is the recurrence
\begin{equation}
    \mathcal{H}_{k k_1 \cdots k_n} = -u_k\, \mathcal{H}_{k_1\cdots k_n} - \sum_{s=1}^{n} P_{k k_s}\, \mathcal{H}_{k_1\cdots \hat k_s \cdots k_n},
    \label{app:hermite_rec_T}
\end{equation}
starting from $\mathcal{H} = 1$ without indices, where $\hat k_s$ means that $k_s$ is omitted. The fourth-order polynomial follows as
\begin{equation}
    \begin{aligned}
        \mathcal{H}_{klmn} &= u_k u_l u_m u_n - P_{kl} u_m u_n - P_{km} u_l u_n \\
        &\quad - P_{kn} u_l u_m - P_{lm} u_k u_n - P_{ln} u_k u_m \\
        &\quad - P_{mn} u_k u_l + P_{kl} P_{mn} + P_{km} P_{ln} + P_{kn} P_{lm}.
    \end{aligned}
\end{equation}
A centre derivative with respect to Gaussian $i$ adds one index to $\mathcal{H}$, and one with respect to Gaussian $j$ adds one index with a minus sign. A covariance derivative adds two indices with the factor $\zeta_{kl}$. Together with $\partial_{c_i} c_i = 1$, this yields the block~\eqref{eq:T_block}.

It is convenient to write the recurrence for a general vector $\bm b$ and symmetric matrix $Q$. For an index list $I = (k_1, \dots, k_n)$, we define $\mathcal{H}(I; \bm b, Q)$ by
\begin{equation}
    \mathcal{H}((r, I); \bm b, Q) = b_r\, \mathcal{H}(I; \bm b, Q) + \sum_{s=1}^{n} Q_{r k_s}\, \mathcal{H}(I \setminus k_s; \bm b, Q),
    \label{app:hermite_rec}
\end{equation}
with $\mathcal{H}(\emptyset; \bm b, Q) = 1$, where $(r, I)$ prepends the index $r$ to $I$ and $I \setminus k_s$ removes its $s$-th entry. Equation~\eqref{app:hermite_rec_T} is the case $\bm b = -\bm u$ and $Q = -P$, i.e., $\mathcal{H}_{k_1\cdots k_n} = \mathcal{H}((k_1, \dots, k_n); -\bm u, -P)$.

\subsection{Liouvillian gradient}
\label{app:derivation_V}

By Eq.~\eqref{eq:V_block}, $\bm V$ requires $\int d\lambda\, \mathcal{N}_i\, \mathcal{L}_W \mathcal{N}_j$ and its first and second derivatives with respect to the centre $\bm\mu_i$. The coefficients $\ell_\nu$ of the monomials of $\mathcal{L}_W$ are real, since $\mathcal{L}_W$ maps real functions onto real functions.

We first integrate a single monomial against the pair. On a Gaussian, both a coordinate and a derivative act on its centre,
\begin{equation}
    \partial_{\bm\xi}\mathcal{N}_j = -\nabla_{\bm\mu_j}\mathcal{N}_j, \qquad \bm\xi\,\mathcal{N}_j = \big(\bm\mu_j + \Sigma_j\nabla_{\bm\mu_j}\big)\mathcal{N}_j,
    \label{app:centre_ops}
\end{equation}
as follows from $\nabla_{\bm\mu_j}\mathcal{N}_j = \Sigma_j^{-1}(\bm\xi - \bm\mu_j)\mathcal{N}_j$. The derivatives with respect to $\bm\mu_j$ can be taken outside the integral and act on $\mathcal{K}_{ij}$. For a single factor, using $\nabla_{\bm\mu_j}\mathcal{K}_{ij} = \bm u\,\mathcal{K}_{ij}$,
\begin{equation}
    \int d\lambda\, \mathcal{N}_i\, \xi_k \mathcal{N}_j = m_k\, \mathcal{K}_{ij}, \qquad \int d\lambda\, \mathcal{N}_i\, \partial_{\xi_k} \mathcal{N}_j = -u_k\, \mathcal{K}_{ij}.
\end{equation}
For two factors,
\begin{equation}
    \begin{aligned}
        \int d\lambda\, \mathcal{N}_i\, \xi_k \xi_l \mathcal{N}_j &= \big(m_k m_l + C_{kl}\big)\, \mathcal{K}_{ij}, \\
        \int d\lambda\, \mathcal{N}_i\, \xi_k \partial_{\xi_l} \mathcal{N}_j &= \big(-m_k u_l - (\Sigma_i P)_{kl}\big)\, \mathcal{K}_{ij}, \\
        \int d\lambda\, \mathcal{N}_i\, \partial_{\xi_k}\partial_{\xi_l} \mathcal{N}_j &= \big(u_k u_l - P_{kl}\big)\, \mathcal{K}_{ij}.
    \end{aligned}
\end{equation}
Each factor is thus replaced by a component of $\bm m$ or of $-\bm u$, and each pair of factors may instead be contracted, with $C$, $-\Sigma_i P$ or $-P$. This is the structure of the recurrence~\eqref{app:hermite_rec}, with
\begin{equation}
    \bm b = \begin{pmatrix} \bm m \\ -\bm u \end{pmatrix}, \qquad Q = \begin{pmatrix} C & -\Sigma_i P \\ -P\Sigma_i & -P \end{pmatrix}.
    \label{app:b_Q}
\end{equation}
To each monomial $\xi_{k_1}\cdots\xi_{k_a}\partial_{\xi_{m_1}}\cdots\partial_{\xi_{m_b}}$ we associate the index list $\omega_\nu = (k_1, \dots, k_a, 2M + m_1, \dots, 2M + m_b)$ of the components of $\bm b$ addressed by its factors: coordinates address the first half of $\bm b$, and derivatives the second. For instance, $q_1\partial_{p_1}$ has $\omega = (1, 3M + 1)$, and $\mathcal{H}(\omega; \bm b, Q) = -m_1 u_{M+1} - (\Sigma_i P)_{1, M+1}$. Summing over monomials yields Eq.~\eqref{eq:Lambda_poly}.

To show that this holds at all orders, we attach sources $\bm\tau$ to the coordinates and $\bm v$ to the derivatives,
\begin{equation}
    Z(\bm\tau, \bm v) = \int d\lambda\, e^{\bm\tau^\top \bm\xi}\, \mathcal{N}_i(\bm\xi)\, \mathcal{N}_j(\bm\xi + \bm v),
\end{equation}
so that $\partial_{\bm\tau}^{I}\partial_{\bm v}^{J}Z$ at $\bm\tau = \bm v = \bm 0$ is the integral of $\bm\xi^I\partial_{\bm\xi}^J$. Since $\mathcal{N}_j(\bm\xi + \bm v)$ is a Gaussian centred at $\bm\mu_j - \bm v$, Eq.~\eqref{app:overlap_kernel} and the Gaussian integral of $e^{\bm\tau^\top\bm\xi}$ give, with $\bm y = (\bm\tau, \bm v)$,
\begin{equation}
    Z = \mathcal{K}_{ij}\, \exp\!\left(\bm b^\top \bm y + \tfrac{1}{2}\bm y^\top Q \bm y\right).
\end{equation}
Each derivative of this exponential at $\bm y = \bm 0$ either brings down a component of $\bm b$ or contracts with an earlier factor through $Q$, which is precisely the recurrence~\eqref{app:hermite_rec}.

It remains to differentiate $\mathcal{K}_{ij}\Lambda_{ij}$ with respect to $\bm\mu_i$. The amplitude gives $\partial_k\mathcal{K}_{ij} = -u_k\mathcal{K}_{ij}$, with $\partial_k \equiv \partial_{(\bm\mu_i)_k}$. The vector $\bm b$ depends linearly on $\bm\mu_i$, with $\partial_k\bm b$ the $k$-th column of
\begin{equation}
    Q_{\mu} = \begin{pmatrix} \Sigma_j P \\ -P \end{pmatrix},
\end{equation}
while $Q$ does not depend on the centres. The chain rule then gives
\begin{equation}
    \begin{aligned}
        \partial_k(\mathcal{K}_{ij}\Lambda_{ij}) &= \mathcal{K}_{ij}\left(-u_k \Lambda_{ij} + g_k\right), \\
        \partial_k\partial_l(\mathcal{K}_{ij}\Lambda_{ij}) &= \mathcal{K}_{ij}\big[(u_k u_l - P_{kl}) \Lambda_{ij} \\
        &\quad - u_k g_l - u_l g_k + g_{kl}\big],
    \end{aligned}
    \label{app:V_centre_derivs}
\end{equation}
with $\bm g = Q_\mu^\top \nabla_{\bm b}\Lambda_{ij}$ and $(g_{kl}) = Q_\mu^\top (\nabla_{\bm b}^2\Lambda_{ij})\, Q_\mu$. These derivatives with respect to $\bm b$ require no new polynomials. By induction on Eq.~\eqref{app:hermite_rec},
\begin{equation}
    \partial_{b_r}\mathcal{H}(I; \bm b, Q) = n_r(I)\, \mathcal{H}(I \setminus r; \bm b, Q),
    \label{app:hermite_b_deriv}
\end{equation}
where $n_r(I)$ is the number of occurrences of $r$ in $I$ and $I \setminus r$ removes one of them. The derivatives of $\Lambda_{ij}$ are thus combinations of the polynomials of shorter index lists already computed for $\Lambda_{ij}$, and the maximal order remains $\max_\nu |\omega_\nu| \le 4$. Finally, the norm $\|\mathcal{L}_W W_{\bm\theta}\|^2$ in the residual~\eqref{eq:variational_residual} follows from the same pair integrals, with $\mathcal{L}_W$ replaced by $\mathcal{L}_W^\dagger \mathcal{L}_W$.

\subsection{Real parts and pullback}
\label{app:branches}

Equations~\eqref{eq:T_block} and~\eqref{eq:V_block} are derivatives of complex Gaussians with respect to their complex parameters. First, the ansatz contains $\mathrm{Re}(G_i) = \frac{1}{2}(G_i + \bar G_i)$, where $\bar G_i$ is again a Gaussian, with parameters $(\bar c_i, \bar{\bm\mu}_i, \Sigma_i)$. Each entry of $T$ therefore contains four pair terms, $G_i G_j$, $G_i \bar G_j$, $\bar G_i G_j$ and $\bar G_i \bar G_j$. Since the covariances, the measure and the coefficients $\ell_\nu$ are real, the last two are the complex conjugates of the first two, and each pair requires only two evaluations: the direct one, $(++)$, and the one with the right Gaussian conjugated, $(+-)$.

Second, the derivatives are taken with respect to the real coordinates $\bm\phi_i = (\mathrm{Re}\,c_i, \mathrm{Im}\,c_i, \mathrm{Re}\,\bm\mu_i, \mathrm{Im}\,\bm\mu_i, \Sigma_i)$. Since $G_i$ is analytic in $c_i$ and $\bm\mu_i$, a derivative with respect to a real part equals the complex derivative, and one with respect to an imaginary part equals $\mathrm{i}$ times it, or $-\mathrm{i}$ times it for $\bar G_i$. Collecting these factors in the constant diagonal matrices $R_\pm$, we obtain
\begin{equation}
    \begin{aligned}
        T_{\bm\phi_i \bm\phi_j} &= \tfrac{1}{2}\mathrm{Re}\big(R_+^\top T^{(ij)}_{++} R_+ + R_+^\top T^{(ij)}_{+-} R_-\big), \\
        \bm V_{\bm\phi_i} &= \tfrac{1}{2}\mathrm{Re}\Big[R_+^\top \sum_{j=1}^{N_G} \big(\bm V^{(ij)}_{++} + \bm V^{(ij)}_{+-}\big)\Big].
    \end{aligned}
    \label{app:real_assembly}
\end{equation}
Finally, the variational parameters $\bm\theta$ determine the coordinates $\bm\phi$ (Appendix~\ref{app:implementation}), and the chain rule with $J = \partial\bm\phi/\partial\bm\theta$ gives
\begin{equation}
    T = J^\top T_{\bm\phi} J, \qquad \bm V = J^\top \bm V_{\bm\phi}.
    \label{app:chart_pullback}
\end{equation}

\section{Implementation details}
\label{app:implementation}

\subsection{Parametrization}
\label{app:parametrization}

The Liouvillian of Sec.~\ref{sec:numerics} and the single-mode cat Liouvillian of Sec.~\ref{sec:cats} are invariant under the parity transformation $a_j \to -a_j$, i.e., $\bm\xi \to -\bm\xi$ in phase space. The two-mode cat and CNOT Liouvillians are invariant under $a \to -a$ and $a_t \to -a_t$ only, i.e., $\bm\xi \to S\bm\xi$ with $S$ diagonal and equal to $-1$ on the quadratures that change sign. The even and odd parts $\dm_\pm = (\dm \pm \Pi\dm\Pi)/2$, with $\Pi$ the corresponding parity operator, therefore evolve independently. A state of definite parity, such as the vacuum or either cat state, is even, while the odd part is traceless and carries all of $\expval{a}$. We may enforce this exactly by adding Gaussians in mirror pairs: each Gaussian $G(\bm\xi; c, \bm\mu, \Sigma)$ is accompanied by its image $G(\bm\xi; \pm c, S\bm\mu, S\Sigma S)$, with which it shares its parameters, the sign being that of the sector. Since $\mathcal{L}_W$ commutes with parity, a Gaussian and its image contribute equally to $T$ and $\bm V$, so that only one Gaussian per pair needs to be differentiated. For the bit-flip rates, the coherent state $\ket{\alpha}$ is split into its even and odd parts, and only the odd part is evolved.

Each mirror pair is described by a complex centre $\bm\mu \in \mathbbm{C}^{2M}$, i.e., $4M$ real parameters, by a covariance $\Sigma$, and by its weight $c$. For the lattice, the $2 \times 2$ block of $\Sigma$ for each mode is that of a squeezed state, $\Sigma_m = \frac{1}{2}e^{-2X_m}$ with $X_m = \left(\begin{smallmatrix} x_m & y_m \\ y_m & -x_m \end{smallmatrix}\right)$, i.e., $n_\Sigma = 2M$ real parameters, as in Ref.~\cite{tosca_variational_2026}. For the cat qubits, we instead take a full covariance $\Sigma = F^\top F$, with $F$ upper triangular and $n_\Sigma = M(2M+1)$, so that a single Gaussian can carry memory--buffer correlations. Note that these correlations are still Gaussian, by definition, and therefore many Gaussians are still needed in order to correctly capture $C(t)$ [Fig.~\ref{fig:two_mode_cat}(c)]. The weights are parametrized as $\mathrm{Re}\, c_g = w_g - \bar w + 1/N_G$, with $\bar w$ the mean over pairs, so that $\sum_j \mathrm{Re}\, c_j = 1$ holds identically in the even sector; in the odd sector, they are free. With $N_G/2$ independent pairs, the number of variational parameters is
\begin{equation}
    n_p = \tfrac{1}{2} N_G\,(4M + n_\Sigma + n_c),
    \label{app:np}
\end{equation}
with $n_c = 2$ for complex weights and $n_c = 1$ for real weights. For the lattice, with real weights, this gives $n_p = 3N_G(M + 1/6)$ to encode $N_G$ Gaussian functions, as in Ref.~\cite{tosca_variational_2026}. The map from these parameters to the primitive coordinates of Appendix~\ref{app:derivation} defines the Jacobian $J$ of Eq.~\eqref{app:chart_pullback}.

\subsection{Evaluation}
\label{app:evaluation}

By Eqs.~\eqref{eq:T_block} and~\eqref{eq:V_block}, every entry of $T$ and $\bm V$ is a sum over pairs of Gaussians, each term of which depends only on the parameters of the two Gaussians of the pair. We therefore build $T$ and $\bm V$ pair by pair. For each pair $(i, j)$, a Cholesky factorization of $\Sigma_i + \Sigma_j$ yields $P$, $\mathcal{K}_{ij}$, $\bm u$ and $\bm m$, from which the Hermite polynomials and the blocks $T^{(ij)}$ and $\bm V^{(ij)}$ follow. After summing the branches and applying $J$ (Appendix~\ref{app:branches}), $T^{(ij)}$ fills the rows of Gaussian $i$ and the columns of Gaussian $j$, and $\bm V^{(ij)}$ the rows of Gaussian $i$. Since $T$ is symmetric, $T^{(ji)} = T^{(ij)\top}$, so that only the pairs with $i \le j$ are evaluated for $T$, while $\bm V$ requires all pairs. All pairs are evaluated simultaneously, in vectorized form.

It remains to solve Eq.~\eqref{eq:tdvp}. Writing the Cholesky decomposition $T = R^\top R$, with $R$ upper triangular, and defining $\bm y$ by $R^\top \bm y = \bm V$, the residual~\eqref{eq:variational_residual} becomes
\begin{equation}
    r^2 = \|R\dot{\bm\theta} - \bm y\|^2 + \|\mathcal{L}_W W_{\bm\theta}\|^2 - \|\bm y\|^2.
\end{equation}
The TDVP is therefore the least-squares problem $\min_{\dot{\bm\theta}}\|R\dot{\bm\theta} - \bm y\|^2$. When Gaussians nearly coincide or carry vanishing weights, $T$ has small eigenvalues and this problem is ill-conditioned. We regularize it in the Tikhonov sense~\cite{kress_tikhonov_1999}, turning the optimization problem into
\begin{equation}
    \min_{\dot{\bm \theta}} \left( \|R\dot{\bm\theta} - \bm y\|^2 + \lambda\|\dot{\bm\theta}\|^2\right),
\end{equation}
whose solution is Eq.~\eqref{eq:eom_regularized}. In practice, $T + \lambda I$ is Cholesky-factored and $\dot{\bm\theta}$ follows from two triangular solves. The regularization damps the directions of $T$ with eigenvalues below $\lambda$, which sets the smallest rates the dynamics can resolve. To make this damping independent of the scale of each parameter, we also use the Jacobi-preconditioned variant, in which $\lambda$ is applied to $D^{-1}TD^{-1}$ with $D = (\mathrm{diag}\,T)^{1/2}$. In this work, we take $\lambda = 10^{-8}$. Other options include the smooth pseudo-inverse employed in Ref.~\cite{medvidovic_variational_2023} or a method based on the SNR of each eigenvalue of $T$ used in Ref.~\cite{schmitt_quantum_2020}.

\subsection{Computational cost}
\label{app:cost}

The analytical gradient requires $\mathcal{O}(N_G^2)$ pair evaluations. With mode-local covariances, the Cholesky factorization of $\Sigma_i + \Sigma_j$ costs $\mathcal{O}(M)$, and each pair block has $\mathcal{O}(M^2)$ entries, each evaluated in a constant number of operations. The Hermite polynomials add a cost proportional to the number of monomials of $\mathcal{L}_W$, which grows linearly with $M$ for nearest-neighbor Liouvillians. The assembly thus costs $\mathcal{O}(N_G^2 M^2)$ in time, and $\mathcal{O}(n_p^2) = \mathcal{O}(N_G^2 M^2)$ in memory to store $T$. Dense AD of the double sum over pairs instead propagates each of the $n_p$ parameter tangents through all $N_G^2$ pairs, although only $\mathcal{O}(N_G)$ of them depend on it, for a cost $\mathcal{O}(n_p N_G^2 M^2) = \mathcal{O}(N_G^3 M^3)$. Pairwise AD differentiates each pair only with respect to its own parameters, which recovers the scaling of the analytical gradient, but it propagates and stores high-order Taylor coefficients for every pair, which increases its prefactor in both time and memory (Sec.~\ref{sec:scaling}).

The Cholesky decomposition of $T + \lambda I$, common to both approaches, costs $\mathcal{O}(n_p^3) = \mathcal{O}(N_G^3 M^3)$ in time but only $\mathcal{O}(n_p^2)$ in memory. It therefore dominates the run time at large $n_p$, but not the memory, which remains set by the storage of $T$.

\section{Two-mode CNOT gate}
\label{app:two_mode_cnot}

Here, we derive the Hamiltonian of the two-mode CNOT gate presented in Ref.~\cite{guillaud_repetition_2019}.

\subsection{Single-mode CNOT} 
We first show that the single-mode Liouvillian~\eqref{eq:cnot_liouvillian}, with $\alpha = \sqrt{\bar n}$ real, implements the CNOT of Eq.~\eqref{eq:cnot}. The first dissipator stabilizes the control in its cat manifold, so that the control memory remains close to one of its wells, $a_c \simeq s\alpha$ with $s = \pm$. Substituting into the target jump operator and using Eq.~\eqref{eq:cnot_coefficients} with $\vartheta = 2\pi t/T$,
\begin{equation}
    L_t = a_t^2 + s\alpha\, c_a(t) + c(t) =
    \begin{cases}
        a_t^2 - \bar n, & s = +, \\
        a_t^2 - \bar n e^{\mathrm{i}\vartheta}, & s = -.
    \end{cases}
    \label{app:cnot_branches}
\end{equation}
For a control in $\ket{\alpha}$, the target is stabilized in the cat manifold of amplitude $\alpha$ throughout. For a control in $\ket{-\alpha}$, it is stabilized in the cat manifold of amplitude $\alpha e^{\mathrm{i}\pi t/T}$, whose wells rotate by $\pi$ during the gate and exchange $\ket{\alpha}_t$ and $\ket{-\alpha}_t$. This is the conditional bit flip of Eq.~\eqref{eq:cnot}. At $t = 0$ and $t = T$, $c_a = 0$ and $c = -\bar n$, so that before and after the gate both cats are stabilized independently. Finally, a target dragged by its rotating dissipator lags behind its wells, which dephases the control. The feed-forward Hamiltonian $H_{\mathrm{fb}}$ of Eq.~\eqref{eq:two_mode_cnot}, applied during the gate, vanishes for $a_c = \alpha$ and reduces to $H_{\rm fb} = -(\pi/T)(a_t^\dagger a_t - \bar n)$ for $a_c = -\alpha$. It thus rotates the target along with its wells and reduces the nonadiabatic phase flips of the control to $(2\pi\bar n\kappa_2 T)^{-1}$~\cite{guillaud_repetition_2019}.

\subsection{Adiabatic reduction} 
Consider a buffer mode $b$ with loss $\kappa_b\mathcal{D}[b]$, coupled to an arbitrary operator $L$ of the other modes through
\begin{equation}
    H_L = g_2\big(L\, b^\dagger + L^\dagger b\big),
    \label{app:cnot_exchange}
\end{equation}
with $g_2$ real. The buffer dynamics is given by the quantum Langevin equation and obeys $\dot b = -\mathrm{i}g_2 L - (\kappa_b/2)\, b$. When it decays fast compared with the dynamics of $L$, it follows $L$ adiabatically, $b \simeq -2\mathrm{i}g_2 L/\kappa_b$, and its loss becomes
\begin{equation}
    \kappa_b\mathcal{D}[b] \;\to\; \kappa_2\mathcal{D}[L], \qquad \kappa_2 = \frac{4|g_2|^2}{\kappa_b}.
    \label{app:cnot_reduction}
\end{equation}
For $L = a^2 - \alpha^2$, Eq.~\eqref{app:cnot_exchange} contains the exchange and drive terms of Eq.~\eqref{eq:two_mode_cat} with $\varepsilon_b = -g_2\alpha^2$, and Eq.~\eqref{app:cnot_reduction} gives the two-photon dissipation of the single-mode cat, with $\kappa_2$ as in Eq.~\eqref{eq:cat_relations}. Each dissipator of Eq.~\eqref{eq:cnot_liouvillian} is therefore produced by its own buffer $b_j$, coupled through Eq.~\eqref{app:cnot_exchange} with
\begin{equation}
    L_c = a_c^2 - \bar n, \qquad L_t = a_t^2 + c_a(t)\, a_c + c(t).
\end{equation}
A single buffer coupled to both operators would instead produce $\kappa_2\mathcal{D}[L_c + L_t]$.

\subsection{Two-mode CNOT Hamiltonian} 
The full Hamiltonian is the sum of the two memory--buffer Hamiltonians $g_2(L_j b_j^\dagger + \mathrm{h.c.})$. The control term is that of an idle two-mode cat, $g_2(a_c^{\dagger 2} b_c + a_c^2 b_c^\dagger) - g_2\bar n(b_c + b_c^\dagger)$. The target term contains the same two-photon exchange, together with the time-dependent buffer drive $g_2 c(t)$ and the beam splitter $g_2 c_a(t)\, a_c b_t^\dagger$, which converts control-memory photons into target-buffer photons:
\begin{equation}
    \begin{aligned}
        g_2\big(L_t b_t^\dagger + \mathrm{h.c.}\big) ={}& g_2\big(a_t^{\dagger 2} b_t + a_t^2 b_t^\dagger\big) \\
        &+ g_2\big[\big(c_a(t)\, a_c + c(t)\big)\, b_t^\dagger + \mathrm{h.c.}\big].
    \end{aligned}
\end{equation}
Adding to each cat the buffer self-Kerr and cross-Kerr terms of Eq.~\eqref{eq:two_mode_cat}, and the feed-forward Hamiltonian, yields Eq.~\eqref{eq:two_mode_cnot} with, for $j = c, t$,
\begin{equation}
    H_j = g_2\big(a_j^{\dagger 2} b_j + a_j^2 b_j^\dagger\big) + \tfrac{K_b}{2} b_j^{\dagger 2} b_j^2 + \chi\, a_j^\dagger a_j\, b_j^\dagger b_j.
    \label{app:cnot_Hj}
\end{equation}
For $K_b = \chi = 0$, $\kappa_b \gg g_2\sqrt{\bar n}$ and $\kappa_b T \gg 1$, Eq.~\eqref{app:cnot_reduction} reduces Eq.~\eqref{eq:two_mode_cnot} to Eq.~\eqref{eq:cnot_liouvillian}. The two-mode model of Sec.~\ref{sec:cnot} is used precisely where these conditions fail. In practice, the two-photon exchange, buffer drive and beam-splitter terms are engineered with a transmon coupling the memories and buffers, whose three- and four-wave mixing is activated by microwave pumps at the corresponding frequency differences, so that the target buffer plays the role of the dump mode of Ref.~\cite{guillaud_repetition_2019}.



\bibliographystyle{quantum}
\bibliography{bibliography}

@article{guillaud_repetition_2019,
	title = {Repetition {Cat} {Qubits} for {Fault}-{Tolerant} {Quantum} {Computation}},
	volume = {9},
	issn = {2160-3308},
	url = {https://link.aps.org/doi/10.1103/PhysRevX.9.041053},
	doi = {10.1103/PhysRevX.9.041053},
	language = {en},
	number = {4},
	urldate = {2024-09-26},
	journal = {Physical Review X},
	author = {Guillaud, Jérémie and Mirrahimi, Mazyar},
	month = dec,
	year = {2019},
	pages = {041053},
}

@article{guillaud_quantum_2023,
	title = {Quantum computation with cat qubits},
	issn = {2590-1990},
	url = {https://scipost.org/10.21468/SciPostPhysLectNotes.72},
	doi = {10.21468/SciPostPhysLectNotes.72},
	language = {en},
	urldate = {2024-09-26},
	journal = {SciPost Physics Lecture Notes},
	author = {Guillaud, Jérémie and Cohen, Joachim and Mirrahimi, Mazyar},
	month = jun,
	year = {2023},
	pages = {72},
}

@misc{li_variational_2026,
	title = {Variational {Multi}-{Gaussian} {Quantum} {Trajectories}},
	url = {http://arxiv.org/abs/2609.30225},
	doi = {10.48550/arXiv.2609.30225},
	urldate = {2026-11-30},
	publisher = {arXiv},
	author = {Li, Zejian and Tosca, Jacopo},
	month = sep,
	year = {2026},
	note = {arXiv:2609.30225 [quant-ph]},
}

@misc{tosca_variational_2026-1,
	title = {Variational {Dynamics} of {Open} {Quantum} {Spin} {Systems} in {Phase} {Space}},
	url = {http://arxiv.org/abs/2604.01165},
	doi = {10.48550/arXiv.2604.01165},
	urldate = {2026-11-30},
	publisher = {arXiv},
	author = {Tosca, Jacopo and Li, Zejian and Carnazza, Francesco and Ciuti, Cristiano},
	month = apr,
	year = {2026},
	note = {arXiv:2604.01165 [quant-ph]},
}

@article{tosca_variational_2026,
	title = {Variational {Multi}-{Gaussian} {Phase}-{Space} {Bosonic} {Dynamics} via {Automatic} {Differentiation}},
	volume = {16},
	issn = {2160-3308},
	url = {https://link.aps.org/doi/10.1103/q3m5-q44b},
	doi = {10.1103/q3m5-q44b},
	language = {en},
	number = {3},
	urldate = {2026-11-30},
	journal = {Physical Review X},
	author = {Tosca, Jacopo and Carnazza, Francesco and Giacomelli, Luca and Ciuti, Cristiano},
	month = sep,
	year = {2026},
	pages = {031077},
}

@misc{ferrari_bit_2026,
	title = {Bit flips, saturation, and quantum chaos in dissipative cat qubits},
	url = {http://arxiv.org/abs/2605.24100},
	doi = {10.48550/arXiv.2605.24100},
	urldate = {2026-11-30},
	publisher = {arXiv},
	author = {Ferrari, Filippo and Cohen, Joachim and Savona, Vincenzo and Minganti, Fabrizio},
	month = may,
	year = {2026},
	note = {arXiv:2605.24100 [quant-ph]},
}

@misc{ferrari_bit_2026-1,
      title={Bit flips are erasures in dissipative cat qubits}, 
      author={Filippo Ferrari and Joachim Cohen and Vincenzo Savona and Fabrizio Minganti},
      year={2026},
      eprint={2607.01375},
      archivePrefix={arXiv},
      primaryClass={quant-ph},
      url={https://arxiv.org/abs/2607.01375}, 
}

@article{rota_quantum_2019,
	title = {Quantum {Critical} {Regime} in a {Quadratically} {Driven} {Nonlinear} {Photonic} {Lattice}},
	volume = {122},
	issn = {0031-9007, 1079-7114},
	url = {https://link.aps.org/doi/10.1103/PhysRevLett.122.110405},
	doi = {10.1103/PhysRevLett.122.110405},
	language = {en},
	number = {11},
	urldate = {2026-12-01},
	journal = {Physical Review Letters},
	author = {Rota, Riccardo and Minganti, Fabrizio and Ciuti, Cristiano and Savona, Vincenzo},
	month = mar,
	year = {2019},
	pages = {110405},
}

@article{bourassa_fast_2021,
	title = {Fast {Simulation} of {Bosonic} {Qubits} via {Gaussian} {Functions} in {Phase} {Space}},
	volume = {2},
	issn = {2691-3399},
	url = {https://link.aps.org/doi/10.1103/PRXQuantum.2.040315},
	doi = {10.1103/PRXQuantum.2.040315},
	language = {en},
	number = {4},
	urldate = {2026-12-06},
	journal = {PRX Quantum},
	author = {Bourassa, J. Eli and Quesada, Nicolás and Tzitrin, Ilan and Száva, Antal and Isacsson, Theodor and Izaac, Josh and Sabapathy, Krishna Kumar and Dauphinais, Guillaume and Dhand, Ish},
	month = oct,
	year = {2021},
	pages = {040315},
}

@article{walschaers_non-gaussian_2021,
	title = {Non-{Gaussian} {Quantum} {States} and {Where} to {Find} {Them}},
	volume = {2},
	issn = {2691-3399},
	url = {https://link.aps.org/doi/10.1103/PRXQuantum.2.030204},
	doi = {10.1103/PRXQuantum.2.030204},
	language = {en},
	number = {3},
	urldate = {2026-12-06},
	journal = {PRX Quantum},
	author = {Walschaers, Mattia},
	month = sep,
	year = {2021},
	pages = {030204},
}

@misc{eeltink_variational_2023,
	title = {Variational dynamics of open quantum systems in phase space},
	url = {http://arxiv.org/abs/2307.07429},
	doi = {10.48550/arXiv.2307.07429},
	urldate = {2026-12-09},
	publisher = {arXiv},
	author = {Eeltink, Debbie and Vicentini, Filippo and Savona, Vincenzo},
	month = jul,
	year = {2023},
	note = {arXiv:2307.07429 [quant-ph]},
}

@article{polkovnikov_phase_2010,
	title = {Phase space representation of quantum dynamics},
	volume = {325},
	copyright = {https://www.elsevier.com/tdm/userlicense/1.0/},
	issn = {00034916},
	url = {https://linkinghub.elsevier.com/retrieve/pii/S0003491610000382},
	doi = {10.1016/j.aop.2010.02.006},
	language = {en},
	number = {8},
	urldate = {2026-12-09},
	journal = {Annals of Physics},
	author = {Polkovnikov, Anatoli},
	month = aug,
	year = {2010},
	pages = {1790--1852},
}

@article{dias_classical_2024,
	title = {Classical simulation of non-{Gaussian} bosonic circuits},
	volume = {110},
	issn = {2469-9926, 2469-9934},
	url = {https://link.aps.org/doi/10.1103/PhysRevA.110.042402},
	doi = {10.1103/PhysRevA.110.042402},
	language = {en},
	number = {4},
	urldate = {2026-12-09},
	journal = {Physical Review A},
	author = {Dias, Beatriz and König, Robert},
	month = oct,
	year = {2024},
	pages = {042402},
}

@misc{solodovnikova_fast_2025,
	title = {Fast simulations of continuous-variable circuits using the coherent state decomposition},
	url = {http://arxiv.org/abs/2508.06175},
	doi = {10.48550/arXiv.2508.06175},
	urldate = {2026-12-09},
	publisher = {arXiv},
	author = {Solodovnikova, Olga and Andersen, Ulrik L. and Neergaard-Nielsen, Jonas S.},
	month = aug,
	year = {2025},
	note = {arXiv:2508.06175 [quant-ph]},
}

@article{marshall_simulation_2023,
	title = {Simulation of quantum optics by coherent state decomposition},
	volume = {1},
	issn = {2837-6714},
	url = {https://opg.optica.org/abstract.cfm?URI=opticaq-1-2-78},
	doi = {10.1364/OPTICAQ.504311},
	language = {en},
	number = {2},
	urldate = {2026-12-09},
	journal = {Optica Quantum},
	author = {Marshall, Jeffrey and Anand, Namit},
	month = dec,
	year = {2023},
	pages = {78},
}

@article{qu_variational_2025,
	title = {Variational approach to the dynamics of dissipative quantum impurity models},
	volume = {111},
	issn = {2469-9950, 2469-9969},
	url = {https://link.aps.org/doi/10.1103/PhysRevB.111.155113},
	doi = {10.1103/PhysRevB.111.155113},
	language = {en},
	number = {15},
	urldate = {2026-12-09},
	journal = {Physical Review B},
	author = {Qu, Yi-Fan and Stefanini, Martino and Shi, Tao and Esslinger, Tilman and Gopalakrishnan, Sarang and Marino, Jamir and Demler, Eugene},
	month = apr,
	year = {2025},
	pages = {155113},
}

@inproceedings{vladimirov_quantum_2014,
  title = {A quantum mechanical version of Price's theorem for {Gaussian} states},
  booktitle = {Proceedings of the Australian Control Conference (AuCC 2014)},
  doi = {10.1109/AUCC.2014.7358675},
  author = {Vladimirov, Igor G.},
  year = {2014},
  pages = {118--123},
}

@book{breuer_theory_2002,
  address = {Oxford ; New York},
  title = {The theory of open quantum systems},
  isbn = {978-0-19-852063-4},
  language = {en},
  publisher = {Oxford University Press},
  author = {Breuer, Heinz-Peter and Petruccione, F.},
  year = {2002},
  doi = {10.1093/acprof:oso/9780199213900.001.0001},
}

@article{blais_circuit_2021,
  title = {Circuit quantum electrodynamics},
  volume = {93},
  issn = {0034-6861, 1539-0756},
  url = {https://link.aps.org/doi/10.1103/RevModPhys.93.025005},
  doi = {10.1103/RevModPhys.93.025005},
  language = {en},
  number = {2},
  urldate = {2024-09-26},
  journal = {Reviews of Modern Physics},
  author = {Blais, Alexandre and Grimsmo, Arne L. and Girvin, S. M. and Wallraff, Andreas},
  month = may,
  year = {2021},
  pages = {025005},
}

@article{orus_tensor_2019,
  title = {Tensor networks for complex quantum systems},
  volume = {1},
  copyright = {2019 Springer Nature Limited},
  issn = {2522-5820},
  url = {https://www.nature.com/articles/s42254-019-0086-7},
  doi = {10.1038/s42254-019-0086-7},
  language = {en},
  number = {9},
  urldate = {2026-12-10},
  journal = {Nature Reviews Physics},
  publisher = {Nature Publishing Group},
  author = {Orús, Román},
  month = sep,
  year = {2019},
  pages = {538--550},
}

@article{nagy_variational_2019,
  title = {Variational {Quantum} {Monte} {Carlo} {Method} with a {Neural}-{Network} {Ansatz} for {Open} {Quantum} {Systems}},
  volume = {122},
  issn = {0031-9007, 1079-7114},
  url = {https://link.aps.org/doi/10.1103/PhysRevLett.122.250501},
  doi = {10.1103/PhysRevLett.122.250501},
  language = {en},
  number = {25},
  urldate = {2026-11-12},
  journal = {Physical Review Letters},
  author = {Nagy, Alexandra and Savona, Vincenzo},
  month = jun,
  year = {2019},
  pages = {250501},
}

@article{vicentini_variational_2019,
  title = {Variational {Neural}-{Network} {Ansatz} for {Steady} {States} in {Open} {Quantum} {Systems}},
  volume = {122},
  issn = {0031-9007, 1079-7114},
  url = {https://link.aps.org/doi/10.1103/PhysRevLett.122.250503},
  doi = {10.1103/PhysRevLett.122.250503},
  language = {en},
  number = {25},
  urldate = {2026-11-12},
  journal = {Physical Review Letters},
  author = {Vicentini, Filippo and Biella, Alberto and Regnault, Nicolas and Ciuti, Cristiano},
  month = jun,
  year = {2019},
  pages = {250503},
}

@article{hartmann_neural-network_2019,
  title = {Neural-{Network} {Approach} to {Dissipative} {Quantum} {Many}-{Body} {Dynamics}},
  volume = {122},
  issn = {0031-9007, 1079-7114},
  url = {https://link.aps.org/doi/10.1103/PhysRevLett.122.250502},
  doi = {10.1103/PhysRevLett.122.250502},
  language = {en},
  number = {25},
  urldate = {2026-11-12},
  journal = {Physical Review Letters},
  author = {Hartmann, Michael J. and Carleo, Giuseppe},
  month = jun,
  year = {2019},
  pages = {250502},
}

@article{yoshioka_constructing_2019,
  title = {Constructing neural stationary states for open quantum many-body systems},
  volume = {99},
  issn = {2469-9950, 2469-9969},
  url = {https://link.aps.org/doi/10.1103/PhysRevB.99.214306},
  doi = {10.1103/PhysRevB.99.214306},
  language = {en},
  number = {21},
  urldate = {2026-12-10},
  journal = {Physical Review B},
  author = {Yoshioka, Nobuyuki and Hamazaki, Ryusuke},
  month = jun,
  year = {2019},
  pages = {214306},
}

@article{yuan_theory_2019,
  title = {Theory of variational quantum simulation},
  volume = {3},
  issn = {2521-327X},
  url = {http://arxiv.org/abs/1812.08767},
  doi = {10.22331/q-2019-10-07-191},
  urldate = {2025-09-09},
  journal = {Quantum},
  author = {Yuan, Xiao and Endo, Suguru and Zhao, Qi and Li, Ying and Benjamin, Simon},
  month = oct,
  year = {2019},
  note = {arXiv:1812.08767 [quant-ph]},
  pages = {191},
}

@article{haegeman_time-dependent_2011,
  title = {Time-{Dependent} {Variational} {Principle} for {Quantum} {Lattices}},
  volume = {107},
  copyright = {http://link.aps.org/licenses/aps-default-license},
  issn = {0031-9007, 1079-7114},
  url = {https://link.aps.org/doi/10.1103/PhysRevLett.107.070601},
  doi = {10.1103/PhysRevLett.107.070601},
  language = {en},
  number = {7},
  urldate = {2026-07-17},
  journal = {Physical Review Letters},
  author = {Haegeman, Jutho and Cirac, J. Ignacio and Osborne, Tobias J. and Pižorn, Iztok and Verschelde, Henri and Verstraete, Frank},
  month = aug,
  year = {2011},
  pages = {070601},
}

@article{haegeman_unifying_2016,
  title = {Unifying time evolution and optimization with matrix product states},
  volume = {94},
  copyright = {http://link.aps.org/licenses/aps-default-license},
  issn = {2469-9950, 2469-9969},
  url = {https://link.aps.org/doi/10.1103/PhysRevB.94.165116},
  doi = {10.1103/PhysRevB.94.165116},
  language = {en},
  number = {16},
  urldate = {2026-07-17},
  journal = {Physical Review B},
  author = {Haegeman, Jutho and Lubich, Christian and Oseledets, Ivan and Vandereycken, Bart and Verstraete, Frank},
  month = oct,
  year = {2016},
  pages = {165116},
}

@article{carusotto_quantum_2013,
  title = {Quantum fluids of light},
  volume = {85},
  copyright = {http://link.aps.org/licenses/aps-default-license},
  issn = {0034-6861, 1539-0756},
  url = {https://link.aps.org/doi/10.1103/RevModPhys.85.299},
  doi = {10.1103/RevModPhys.85.299},
  language = {en},
  number = {1},
  urldate = {2026-12-10},
  journal = {Reviews of Modern Physics},
  author = {Carusotto, Iacopo and Ciuti, Cristiano},
  month = feb,
  year = {2013},
  pages = {299--366},
}

@article{sieberer_universality_2025,
  title = {Universality in driven open quantum matter},
  volume = {97},
  issn = {0034-6861, 1539-0756},
  url = {https://link.aps.org/doi/10.1103/RevModPhys.97.025004},
  doi = {10.1103/RevModPhys.97.025004},
  language = {en},
  number = {2},
  urldate = {2026-12-10},
  journal = {Reviews of Modern Physics},
  author = {Sieberer, Lukas M. and Buchhold, Michael and Marino, Jamir and Diehl, Sebastian},
  month = jun,
  year = {2025},
  pages = {025004},
}

@article{mirrahimi_dynamically_2014,
  title = {Dynamically protected cat-qubits: a new paradigm for universal quantum computation},
  volume = {16},
  issn = {1367-2630},
  shorttitle = {Dynamically protected cat-qubits},
  url = {http://arxiv.org/abs/1312.2017},
  doi = {10.1088/1367-2630/16/4/045014},
  language = {en},
  number = {4},
  urldate = {2024-09-26},
  journal = {New Journal of Physics},
  author = {Mirrahimi, Mazyar and Leghtas, Zaki and Albert, Victor V. and Touzard, Steven and Schoelkopf, Robert J. and Jiang, Liang and Devoret, Michel H.},
  month = apr,
  year = {2014},
  pages = {045014},
}

@article{gottesman_encoding_2001,
  title = {Encoding a qubit in an oscillator},
  volume = {64},
  copyright = {http://link.aps.org/licenses/aps-default-license},
  issn = {1050-2947, 1094-1622},
  url = {https://link.aps.org/doi/10.1103/PhysRevA.64.012310},
  doi = {10.1103/PhysRevA.64.012310},
  language = {en},
  number = {1},
  urldate = {2026-03-19},
  journal = {Physical Review A},
  author = {Gottesman, Daniel and Kitaev, Alexei and Preskill, John},
  month = jun,
  year = {2001},
  pages = {012310},
}

@article{hahn_classical_2025,
  title = {Classical simulation and quantum resource theory of non-{Gaussian} optics},
  volume = {9},
  url = {https://quantum-journal.org/papers/q-2025-10-13-1881/},
  doi = {10.22331/q-2025-10-13-1881},
  language = {en},
  urldate = {2026-12-10},
  journal = {Quantum},
  publisher = {Verein zur Förderung des Open Access Publizierens in den Quantenwissenschaften},
  author = {Hahn, Oliver and Takagi, Ryuji and Ferrini, Giulia and Yamasaki, Hayata},
  month = oct,
  year = {2025},
  pages = {1881},
}

@article{baydin_automatic_2018,
  title = {Automatic {Diﬀerentiation} in {Machine} {Learning}: a {Survey}},
  author = {Baydin, Atılım Gunes and Pearlmutter, Barak A and Radul, Alexey Andreyevich and Siskind, Jeﬀrey Mark},
  year = {2018},
  language = {en},
  journal = {Journal of Machine Learning Research},
  volume = {18},
  pages = {1-43},
  doi = {10.48550/arXiv.1502.05767},
  
}

@article{finazzi_corner-space_2015,
  title = {Corner-{Space} {Renormalization} {Method} for {Driven}-{Dissipative} {Two}-{Dimensional} {Correlated} {Systems}},
  volume = {115},
  copyright = {http://link.aps.org/licenses/aps-default-license},
  issn = {0031-9007, 1079-7114},
  url = {https://link.aps.org/doi/10.1103/PhysRevLett.115.080604},
  doi = {10.1103/PhysRevLett.115.080604},
  language = {en},
  number = {8},
  urldate = {2025-09-15},
  journal = {Physical Review Letters},
  author = {Finazzi, S. and Le Boité, A. and Storme, F. and Baksic, A. and Ciuti, C.},
  month = aug,
  year = {2015},
  pages = {080604},
}

@book{riley_methods_2006, 
    place={Cambridge}, 
    edition={3}, 
    title={Mathematical Methods for Physics and Engineering: A Comprehensive Guide}, 
    publisher={Cambridge University Press}, 
    author={Riley, K. F. and Hobson, M. P. and Bence, S. J.}, 
    year={2006},
    doi = {10.1017/CBO9780511810763}}

@article{medvidovic_variational_2023,
  title = {Variational {Quantum} {Dynamics} of {Two}-{Dimensional} {Rotor} {Models}},
  volume = {4},
  issn = {2691-3399},
  url = {https://link.aps.org/doi/10.1103/PRXQuantum.4.040302},
  doi = {10.1103/PRXQuantum.4.040302},
  language = {en},
  number = {4},
  urldate = {2026-12-11},
  journal = {PRX Quantum},
  author = {Medvidović, Matija and Sels, Dries},
  month = oct,
  year = {2023},
  pages = {040302},
}

@article{putterman_hardware-efficient_2025,
  title = {Hardware-efficient quantum error correction via concatenated bosonic qubits},
  volume = {638},
  copyright = {2025 The Author(s)},
  issn = {1476-4687},
  url = {https://www.nature.com/articles/s41586-025-08642-7},
  doi = {10.1038/s41586-025-08642-7},
  language = {en},
  number = {8052},
  urldate = {2026-12-14},
  journal = {Nature},
  publisher = {Nature Publishing Group},
  author = {Putterman, Harald and others},
  month = feb,
  year = {2025},
  pages = {927--934},
}

@article{reglade_quantum_2024,
  title = {Quantum control of a cat-qubit with bit-flip times exceeding ten seconds},
  volume = {629},
  issn = {0028-0836, 1476-4687},
  url = {http://arxiv.org/abs/2307.06617},
  doi = {10.1038/s41586-024-07294-3},
  number = {8013},
  urldate = {2026-01-30},
  journal = {Nature},
  author = {Réglade, Ulysse and others},
  month = may,
  year = {2024},
  pages = {778--783},
}

@article{carde_flux-pump-induced_2025,
  title = {Flux-pump-induced degradation of {T} 1 for dissipative cat qubits},
  volume = {23},
  issn = {2331-7019},
  url = {https://link.aps.org/doi/10.1103/PhysRevApplied.23.024073},
  doi = {10.1103/PhysRevApplied.23.024073},
  language = {en},
  number = {2},
  urldate = {2026-12-14},
  journal = {Physical Review Applied},
  author = {Carde, Léon and Rouchon, Pierre and Cohen, Joachim and Petrescu, Alexandru},
  month = feb,
  year = {2025},
  pages = {024073},
}

@article{puri_stabilized_2019,
  title = {Stabilized {Cat} in a {Driven} {Nonlinear} {Cavity}: {A} {Fault}-{Tolerant} {Error} {Syndrome} {Detector}},
  volume = {9},
  issn = {2160-3308},
  shorttitle = {Stabilized {Cat} in a {Driven} {Nonlinear} {Cavity}},
  url = {https://link.aps.org/doi/10.1103/PhysRevX.9.041009},
  doi = {10.1103/PhysRevX.9.041009},
  language = {en},
  number = {4},
  urldate = {2024-09-26},
  journal = {Physical Review X},
  author = {Puri, Shruti and Grimm, Alexander and Campagne-Ibarcq, Philippe and Eickbusch, Alec and Noh, Kyungjoo and Roberts, Gabrielle and Jiang, Liang and Mirrahimi, Mazyar and Devoret, Michel H. and Girvin, S. M.},
  month = oct,
  year = {2019},
  pages = {041009},
}

@article{puri_engineering_2017,
  title = {Engineering the quantum states of light in a {Kerr}-nonlinear resonator by two-photon driving},
  volume = {3},
  issn = {2056-6387},
  url = {https://www.nature.com/articles/s41534-017-0019-1},
  doi = {10.1038/s41534-017-0019-1},
  language = {en},
  number = {1},
  urldate = {2024-09-26},
  journal = {npj Quantum Information},
  author = {Puri, Shruti and Boutin, Samuel and Blais, Alexandre},
  month = apr,
  year = {2017},
  pages = {18},
}

@article{grimm_stabilization_2020,
  title = {Stabilization and operation of a {Kerr}-cat qubit},
  volume = {584},
  issn = {0028-0836, 1476-4687},
  url = {https://www.nature.com/articles/s41586-020-2587-z},
  doi = {10.1038/s41586-020-2587-z},
  language = {en},
  number = {7820},
  urldate = {2024-09-26},
  journal = {Nature},
  author = {Grimm, A. and Frattini, N. E. and Puri, S. and Mundhada, S. O. and Touzard, S. and Mirrahimi, M. and Girvin, S. M. and Shankar, S. and Devoret, M. H.},
  month = aug,
  year = {2020},
  pages = {205--209},
}

@article{lescanne_exponential_2020,
  title = {Exponential suppression of bit-flips in a qubit encoded in an oscillator},
  volume = {16},
  copyright = {2020 The Author(s), under exclusive licence to Springer Nature Limited},
  issn = {1745-2481},
  url = {https://www.nature.com/articles/s41567-020-0824-x},
  doi = {10.1038/s41567-020-0824-x},
  language = {en},
  number = {5},
  urldate = {2026-03-14},
  journal = {Nature Physics},
  publisher = {Nature Publishing Group},
  author = {Lescanne, Raphaël and Villiers, Marius and Peronnin, Théau and Sarlette, Alain and Delbecq, Matthieu and Huard, Benjamin and Kontos, Takis and Mirrahimi, Mazyar and Leghtas, Zaki},
  month = may,
  year = {2020},
  pages = {509--513},
}

@article{leghtas_confining_2015,
  title = {Confining the state of light to a quantum manifold by engineered two-photon loss},
  volume = {347},
  url = {https://www.science.org/doi/10.1126/science.aaa2085},
  doi = {10.1126/science.aaa2085},
  number = {6224},
  urldate = {2026-12-14},
  journal = {Science},
  publisher = {American Association for the Advancement of Science},
  author = {Leghtas, Z. and others},
  month = feb,
  year = {2015},
  pages = {853--857},
}

@article{weimer_simulation_2021,
  title = {Simulation methods for open quantum many-body systems},
  volume = {93},
  issn = {0034-6861, 1539-0756},
  url = {https://link.aps.org/doi/10.1103/RevModPhys.93.015008},
  doi = {10.1103/RevModPhys.93.015008},
  language = {en},
  number = {1},
  urldate = {2026-07-17},
  journal = {Reviews of Modern Physics},
  author = {Weimer, Hendrik and Kshetrimayum, Augustine and Orús, Román},
  month = mar,
  year = {2021},
  pages = {015008},
}

@book{gardiner_quantum_2004,
  title     = {Quantum Noise: A Handbook of Markovian and Non-Markovian Quantum Stochastic Methods with Applications to Quantum Optics},
  author    = {Gardiner, Crispin W. and Zoller, Peter},
  year      = {2004},
  edition   = {3rd},
  publisher = {Springer},
  address   = {Berlin, Heidelberg},
  series    = {Springer Series in Synergetics},
  isbn      = {978-3-540-22301-6},
  doi = {10.48550/arXiv.quant-ph/9702030},
}

@misc{bradbury_jax_2018,
  author = {James Bradbury and Roy Frostig and Peter Hawkins and Matthew James Johnson and Yash Katariya and Chris Leary and Dougal Maclaurin and George Necula and Adam Paszke and Jake Vander{P}las and Skye Wanderman-{M}ilne and Qiao Zhang},
  title = {{JAX}: composable transformations of {P}ython+{N}um{P}y programs},
  url = {http://github.com/jax-ml/jax},
  version = {0.3.13},
  year = {2018},
}

@misc{goutte_vamos_2026,
  author       = {Goutte, Leo},
  title        = {{VAMOS}: {V}ariational {A}nalytic {M}ulti-gaussian {O}pen quantum system {S}olver},
  year         = {2026},
  howpublished = {GitHub repository},
  url          = {https://github.com/leogoutte/VAMOS},
  note         = {Version 0.1.0}
}

@article{byrd_limited_1995,
  author  = {Byrd, R. H. and Lu, P. and Nocedal, J. and Zhu, C.},
  title   = {A Limited Memory Algorithm for Bound Constrained Optimization},
  journal = {SIAM J. Sci. Comput.},
  year    = {1995},
  volume  = {16},
  number  = {5},
  pages   = {1190--1208},
  doi     = {10.1137/0916069}
}

@article{werner_positive_2016,
  title = {Positive {Tensor} {Network} {Approach} for {Simulating} {Open} {Quantum} {Many}-{Body} {Systems}},
  volume = {116},
  copyright = {http://link.aps.org/licenses/aps-default-license},
  issn = {0031-9007, 1079-7114},
  url = {https://link.aps.org/doi/10.1103/PhysRevLett.116.237201},
  doi = {10.1103/PhysRevLett.116.237201},
  language = {en},
  number = {23},
  urldate = {2025-11-03},
  journal = {Physical Review Letters},
  author = {Werner, A. H. and Jaschke, D. and Silvi, P. and Kliesch, M. and Calarco, T. and Eisert, J. and Montangero, S.},
  month = jun,
  year = {2016},
  pages = {237201},
}

@article{schmitt_quantum_2020,
  title = {Quantum {Many}-{Body} {Dynamics} in {Two} {Dimensions} with {Artificial} {Neural} {Networks}},
  volume = {125},
  issn = {0031-9007, 1079-7114},
  url = {https://link.aps.org/doi/10.1103/PhysRevLett.125.100503},
  doi = {10.1103/PhysRevLett.125.100503},
  language = {en},
  number = {10},
  urldate = {2026-12-15},
  journal = {Physical Review Letters},
  author = {Schmitt, Markus and Heyl, Markus},
  month = sep,
  year = {2020},
  pages = {100503},
}

@article{putterman_preserving_2025,
  title = {Preserving {Phase} {Coherence} and {Linearity} in {Cat} {Qubits} with {Exponential} {Bit}-{Flip} {Suppression}},
  volume = {15},
  issn = {2160-3308},
  url = {https://link.aps.org/doi/10.1103/PhysRevX.15.011070},
  doi = {10.1103/PhysRevX.15.011070},
  language = {en},
  number = {1},
  urldate = {2026-12-15},
  journal = {Physical Review X},
  author = {Putterman, Harald and others},
  month = mar,
  year = {2025},
  pages = {011070},
}

@article{lubich_projector-splitting_2014,
  title = {A projector-splitting integrator for dynamical low-rank approximation},
  volume = {54},
  issn = {1572-9125},
  url = {https://doi.org/10.1007/s10543-013-0454-0},
  doi = {10.1007/s10543-013-0454-0},
  language = {en},
  number = {1},
  urldate = {2026-12-15},
  journal = {BIT Numerical Mathematics},
  author = {Lubich, Christian and Oseledets, Ivan V.},
  month = mar,
  year = {2014},
  pages = {171--188},
}

@incollection{kress_tikhonov_1999,
  address = {New York, NY},
  title = {Tikhonov {Regularization}},
  isbn = {978-1-4612-0559-3},
  url = {https://doi.org/10.1007/978-1-4612-0559-3_16},
  doi = {10.1007/978-1-4612-0559-3_16},
  language = {en},
  urldate = {2026-12-15},
  booktitle = {Linear {Integral} {Equations}},
  publisher = {Springer},
  author = {Kress, Rainer},
  editor = {Kress, Rainer},
  year = {1999},
  pages = {290--307},
}

@article{mitroy_theory_2013,
  title = {Theory and application of explicitly correlated {Gaussians}},
  volume = {85},
  copyright = {http://link.aps.org/licenses/aps-default-license},
  issn = {0034-6861, 1539-0756},
  url = {https://link.aps.org/doi/10.1103/RevModPhys.85.693},
  doi = {10.1103/RevModPhys.85.693},
  language = {en},
  number = {2},
  urldate = {2026-12-22},
  journal = {Reviews of Modern Physics},
  author = {Mitroy, Jim and Bubin, Sergiy and Horiuchi, Wataru and Suzuki, Yasuyuki and Adamowicz, Ludwik and Cencek, Wojciech and Szalewicz, Krzysztof and Komasa, Jacek and Blume, D. and Varga, Kálmán},
  month = may,
  year = {2013},
  pages = {693--749},
}

@article{fedorov_analytic_2016,
  title = {Analytic {Matrix} {Elements} and {Gradients} with {Shifted} {Correlated} {Gaussians}},
  volume = {58},
  issn = {1432-5411},
  url = {https://doi.org/10.1007/s00601-016-1183-0},
  doi = {10.1007/s00601-016-1183-0},
  language = {en},
  number = {1},
  urldate = {2026-12-22},
  journal = {Few-Body Systems},
  author = {Fedorov, D. V.},
  month = dec,
  year = {2016},
  pages = {21},
}

@article{richings_quantum_2015,
  title = {Quantum dynamics simulations using {Gaussian} wavepackets: the {vMCG} method},
  volume = {34},
  issn = {0144-235X},
  shorttitle = {Quantum dynamics simulations using {Gaussian} wavepackets},
  url = {https://doi.org/10.1080/0144235X.2015.1051354},
  doi = {10.1080/0144235X.2015.1051354},
  number = {2},
  urldate = {2026-12-22},
  journal = {International Reviews in Physical Chemistry},
  publisher = {Taylor \& Francis},
  author = {Richings, G.W. and Polyak, I. and Spinlove, K.E. and Worth, G.A. and Burghardt, I. and Lasorne, B.},
  month = apr,
  year = {2015},
  pages = {269--308},
}

@article{hasegawa_variational_2015,
  title = {Variational superposed {Gaussian} approximation for time-dependent solutions of {Langevin} equations},
  volume = {91},
  copyright = {http://link.aps.org/licenses/aps-default-license},
  issn = {1539-3755, 1550-2376},
  url = {https://link.aps.org/doi/10.1103/PhysRevE.91.042912},
  doi = {10.1103/PhysRevE.91.042912},
  language = {en},
  number = {4},
  urldate = {2026-12-22},
  journal = {Physical Review E},
  author = {Hasegawa, Yoshihiko},
  month = apr,
  year = {2015},
  pages = {042912},
}

\end{document}